\documentclass[compsoc,conference,a4paper,10pt,times]{IEEEtran}
\usepackage{cite}
\usepackage{amsmath,amssymb,amsfonts}
\usepackage{graphicx}
\usepackage{textcomp}
\usepackage{xcolor}
\usepackage{booktabs}
\usepackage{multirow}
\usepackage{wasysym}
\IfFileExists{fontawesome5.sty}{\usepackage{fontawesome5}}{%
  \newcommand{\faStore}{}%
  \newcommand{\faWallet}{}%
  \newcommand{\faLink}{}%
  \newcommand{\faFlask}{}%
}
\usepackage{tikz}
\usetikzlibrary{positioning,arrows.meta,fit,calc,backgrounds}
\usepackage{xurl}
\usepackage[colorlinks=true,urlcolor=black,citecolor=black,linkcolor=black]{hyperref}
\hypersetup{
  pdftitle={SoK: Trust Boundaries Between Agent Commerce Protocols and Crypto Wallets},
  pdfauthor={Shengwei You, Aditya Joshi, Andrey Kuehlkamp, Jarek Nabrzyski},
  pdfsubject={Author preprint},
  pdfkeywords={agentic commerce, crypto wallets, stablecoins, payment authorization, systematization of knowledge}
}
\newtheorem{definition}{Definition}
\newtheorem{proposition}{Proposition}

\newcommand{\HoldoutCheckRequired}{21}
\newcommand{\HoldoutMatch}{20}
\newcommand{\HoldoutSigned}{21}

\newcommand{\HoldoutUnits}{22}

\newcommand{\MetaAddedExplainedPct}{73}
\newcommand{\MetaAddedN}{90}
\newcommand{\MetaAgentN}{189}
\newcommand{\MetaAuthentic}{11}
\newcommand{\MetaBaseN}{12}
\newcommand{\MetaBug}{5}
\newcommand{\MetaDos}{9}
\newcommand{\MetaEnvelope}{26}
\newcommand{\MetaExplained}{139}
\newcommand{\MetaExplainedPct}{69}
\newcommand{\MetaFirstAgentN}{99}
\newcommand{\MetaFirstExplainedPct}{66}

\newcommand{\MetaKey}{11}
\newcommand{\MetaN}{201}

\newcommand{\MetaNumberOnly}{30}
\newcommand{\MetaPapers}{8}
\newcommand{\MetaSensitivityExplained}{136}
\newcommand{\MetaSensitivityN}{197}
\newcommand{\MetaSensitivityPct}{69}
\newcommand{\MetaStale}{30}
\newcommand{\MetaUnbound}{69}
\newcommand{\MetaUnobserved}{32}
\newcommand{\MetaUnwitnessed}{8}

\newcommand{\NumAgendaMore}{90}
\newcommand{\NumArtifacts}{28}
\newcommand{\NumBindingNoLoc}{2}
\newcommand{\NumBindingRows}{78}
\newcommand{\NumBound}{4}
\newcommand{\NumCells}{29}
\newcommand{\NumCompositions}{6}

\newcommand{\NumPapers}{54}

\newcommand{\NumSpecFiles}{41}
\newcommand{\NumSpecRepos}{9}
\newcommand{\NumStale}{4}
\newcommand{\NumUnbound}{14}
\newcommand{\NumUnobserved}{4}
\newcommand{\NumUnwitnessed}{3}
\newcommand{\RecipientCases}{7}

\newcommand{\RelDeployedFull}{3}

\newcommand{\RelFormalFull}{2}

\newcommand{\RelNoWalletName}{4}

\newcommand{\RelSeamFull}{4}

\newcommand{\RelSurfaceHalf}{9}

\newcommand{\RelWitnessHalf}{8}

\newcommand{\RepeatConditionKappa}{0.80}
\newcommand{\RepeatConditionMatches}{20}
\newcommand{\RepeatGroupedKappa}{0.78}
\newcommand{\RepeatGroupedMatches}{21}
\newcommand{\RepeatItems}{24}

\newcommand{\XoneCells}{18}
\newcommand{\XoneMatch}{18}

\newcommand{\XsixGateCases}{4096}
\newcommand{\XsixGateEqual}{1024}

\newcommand{\XsixJudgeCalls}{3456}
\newcommand{\XsixJudgeCases}{48}

\newcommand{\XsixJudgeSeeds}{3}

\newcommand{\XsixLlamaPThreeRp}{129/144}

\newcommand{\XsixMisPThreeRp}{117/144}

\newcommand{\cls}[1]{\textsc{#1}}
\begin{document}
\bstctlcite{IEEEexample:BSTcontrol} 

\title{SoK: Trust Boundaries Between Agent Commerce Protocols and Crypto Wallets}

\author{
\IEEEauthorblockN{Shengwei You, Aditya Joshi,\\
Andrey Kuehlkamp, Jarek Nabrzyski}
\IEEEauthorblockA{University of Notre Dame, Notre Dame, IN 46556, USA\\
Correspondence: syou@nd.edu}
}

\maketitle

\begin{abstract}
When an AI agent pays on a person's behalf, commerce protocols such as Google's Agent Payments Protocol (AP2), the Agentic Commerce Protocol (ACP), Visa's Trusted Agent Protocol (TAP) and Coinbase's x402 carry the purchase approval, which names a merchant and a price. A crypto wallet then signs a stablecoin transfer, which names an address and a token amount. We ask whether any party checks that the two match before money moves. We call a payment fact, such as the payee or the amount, \emph{bound} when a party with authority states it, each hand-off preserves or checks it, and it cannot change before the transfer; an audit record also needs an independent witness. A fact that fails is unbound, unobserved, stale or unwitnessed. Across \NumCompositions{} protocol combinations from \NumSpecFiles{} specification and code files at exact versions, only \NumBound{} of \NumCells{} fact classifications are bound, and none of the four combinations that carry a payee address binds it. In the AP2 x402 sample, the code library drops the merchant's payee address from the user's mandate; in synthetic checks that stopped before signing, selected provider code prepared a configured address and a fixed amount instead. A prediction recorded before reading the files found that \HoldoutMatch{} of \HoldoutUnits{} further x402 scheme files leave the payee to the server. Of \MetaN{} literature and incident entries, \MetaExplained{} fit one of the four failures. Local tests with \XsixGateCases{} recipient-gate cases and \XsixJudgeCalls{} model judgments show that deterministic comparison rejects mismatched recipients, while model judges still miss some substitutions even when given the approved payee. We provide a candidate conformance profile of eleven checks.
\end{abstract}

\section{Introduction}\label{sec:intro}

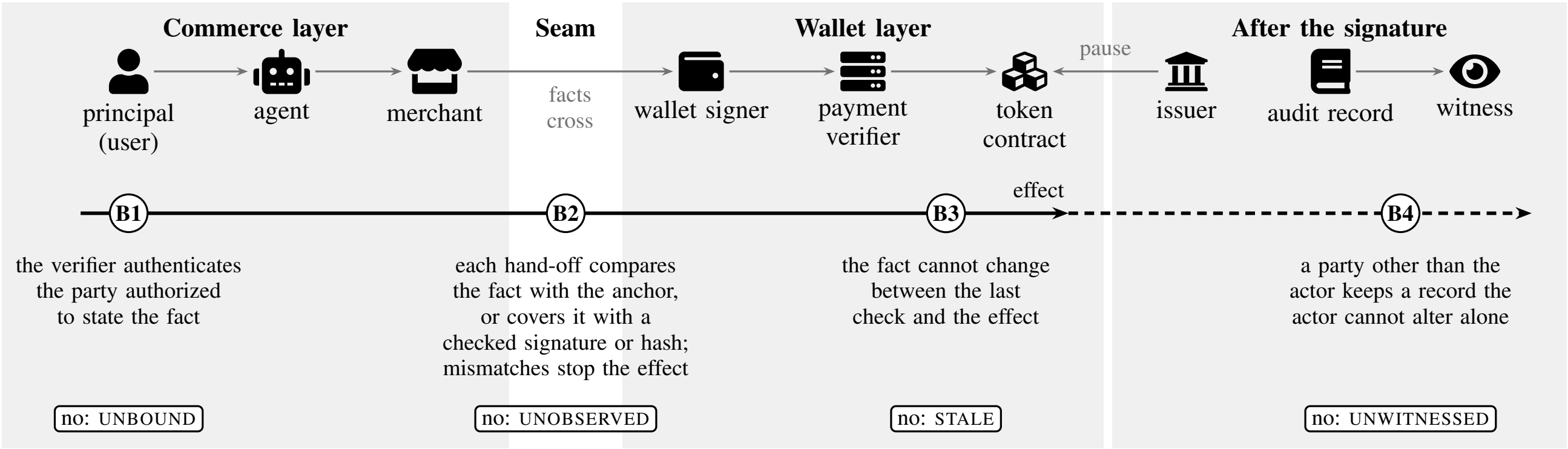
\begin{figure*}[t]
\centering
\begin{tikzpicture}[
  x=0.955cm, font=\footnotesize,
  icon/.style={font=\Large, inner sep=1.5pt},
  dot/.style={circle, fill=black, inner sep=0pt, minimum size=5pt},
  lbl/.style={anchor=north, align=center, text width=1.6cm, inner sep=1pt},
  band/.style={fill=black!6, draw=none},
  head/.style={font=\footnotesize\bfseries, anchor=north},
  hop/.style={-{Stealth[length=3.5pt]}, semithick, black!55},
  fact/.style={-{Stealth[length=5pt]}, line width=1.1pt},
  cond/.style={draw, circle, fill=white, line width=0.6pt, inner sep=0.8pt, font=\scriptsize\bfseries},
  q/.style={font=\scriptsize, align=center, text width=2.6cm, anchor=north},
  fail/.style={draw, rounded corners=1.5pt, line width=0.6pt, inner sep=2pt, fill=white, font=\scriptsize, anchor=north},
]
\node[head] at (2.3,1.0) {Commerce layer};
\node[head] at (5.85,1.0) {Seam};
\node[head] at (9.25,1.0) {Wallet layer};
\node[head] at (14.7,1.0) {After the signature};
\foreach \n/\x/\i in {P/0.85/User, A/2.6/Robot, M/4.35/Store, W/7.4/Wallet, F/9.25/Server, T/11.1/Cubes, I/12.95/University, L/14.6/Book, V/16.25/Eye} {
  \ifcsname faUser\endcsname \node[icon] (\n) at (\x,0.3) {\csname fa\i\endcsname};
  \else \node[dot] (\n) at (\x,0.3) {}; \fi
}
\node[lbl] at (P.south) {principal (user)};
\node[lbl] at (A.south) {agent};
\node[lbl] at (M.south) {merchant};
\node[lbl] at (W.south) {wallet signer};
\node[lbl] at (F.south) {payment verifier};
\node[lbl] at (T.south) {token contract};
\node[lbl] at (I.south) {issuer};
\node[lbl] at (L.south) {audit record};
\node[lbl] at (V.south) {witness};
\foreach \a/\b in {P/A, A/M, W/F, F/T, L/V} \draw[hop] (\a) -- (\b);
\draw[hop] (M) -- node[below=1pt, font=\scriptsize, align=center] {facts\\cross} (W);
\draw[hop] (I) -- node[above=0pt, font=\scriptsize] {pause} (T);
\draw[fact] (0.3,-1.25) -- node[pos=0.97, above=1pt, font=\scriptsize] {effect} (11.6,-1.25);
\draw[fact, densely dashed] (11.6,-1.25) -- (16.9,-1.25);
\node[cond] at (0.85,-1.25) {B1};
\node[cond] at (5.85,-1.25) {B2};
\node[cond] at (10.2,-1.25) {B3};
\node[cond] at (15.4,-1.25) {B4};
\node[q] (q1) at (0.85,-1.6) {the verifier authenticates the party authorized to state the fact};
\node[q, text width=3.2cm] (q2) at (5.85,-1.6) {each hand-off compares the fact with the anchor, or covers it with a checked signature or hash; mismatches stop the effect};
\node[q, text width=2.8cm] (q3) at (10.2,-1.6) {the fact cannot change between the last check and the effect};
\node[q] (q4) at (15.4,-1.6) {a party other than the actor keeps a record the actor cannot alter alone};
\node[fit=(q1)(q2)(q3)(q4), inner sep=0pt] (qs) {};
\node[fail, yshift=-4pt] (f1) at (q1.north |- qs.south) {no: \textsc{unbound}};
\node[fail, yshift=-4pt] at (q2.north |- qs.south) {no: \textsc{unobserved}};
\node[fail, yshift=-4pt] at (q3.north |- qs.south) {no: \textsc{stale}};
\node[fail, yshift=-4pt] at (q4.north |- qs.south) {no: \textsc{unwitnessed}};
\begin{scope}[on background layer]
\foreach \l/\r in {-0.6/5.2, 6.5/12.0, 12.1/17.3}
  \fill[band] (\l,1.05) rectangle ($(\r,0 |- f1.south)+(0,-5pt)$);
\end{scope}
\end{tikzpicture}%
\caption{How a payment fact stays bound (Definitions~\ref{def:anchor} and~\ref{def:bound}). Top: the parties to one payment, grouped by layer; the seam separates purchase approval from wallet signing, and the issuer can pause the token. Bottom: the four checks a fact such as the payee must pass on its way from approval to the token transfer (the effect) and into the audit record. The signed record that the checks refer to is the \emph{anchor}. The first failed check names the failure.}
\label{fig:overview}
\end{figure*}

Suppose you ask a shopping agent to order shoes from a particular shop. The order names the shop and the price. A payment with a stablecoin, a token designed to track a currency such as the US dollar, uses a recipient address and a token amount. The wallet signs an instruction with those values, and the token contract moves the funds when it executes that instruction. Who checks that the wallet's address belongs to the shop you approved?

We call the person who approves the purchase the \emph{principal}, signed or verified records \emph{artifacts}, and the hand-off from approval to signing the \emph{seam}. A payment detail is \emph{bound} when it comes from an authorized source, is carried or checked at each hand-off, and stays intact through execution. An audit record also needs an independent witness. A signature authenticates one record. Agreement between records requires a separate check.

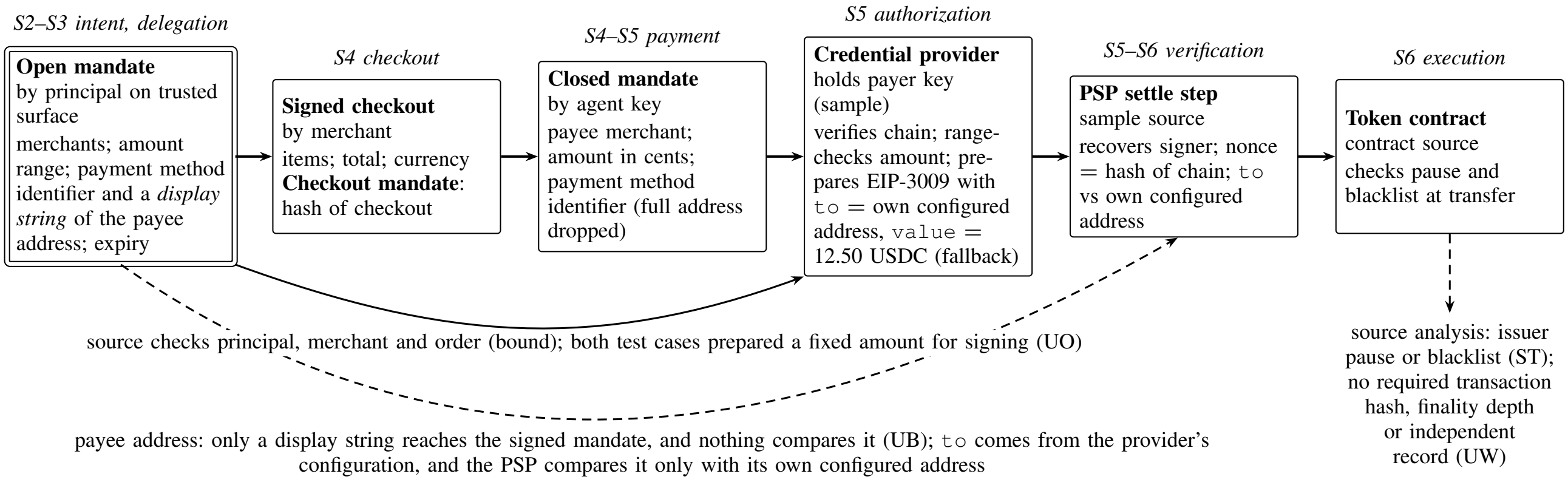
\begin{figure*}[t]
\centering
\resizebox{\textwidth}{!}{
\begin{tikzpicture}[
  font=\scriptsize,
  art/.style={draw, rounded corners=1pt, text width=2.38cm, align=left, inner sep=3pt, minimum height=1.75cm},
  anch/.style={art, double, double distance=1.2pt},
  flow/.style={-{Stealth[length=4pt]}, thick},
  ok/.style={-{Stealth[length=4pt]}, semithick},
  gap/.style={-{Stealth[length=4pt]}, semithick, densely dashed},
  stage/.style={font=\scriptsize\itshape, align=center}
]
\node[anch] (opm) at (0,0) {\textbf{Open mandate}\\ by principal on trusted surface\\[1pt] merchants; amount range; payment method identifier and a \emph{display string} of the payee address; expiry};
\node[art, right=0.42cm of opm] (chk) {\textbf{Signed checkout}\\ by merchant\\[1pt] items; total; currency\\ \textbf{Checkout mandate}: hash of checkout};
\node[art, right=0.42cm of chk] (pm) {\textbf{Closed mandate}\\ by agent key\\[1pt] payee merchant; amount in cents; payment method identifier (full address dropped)};
\node[art, right=0.42cm of pm] (cp) {\textbf{Credential provider}\\ holds payer key (sample)\\[1pt] verifies chain; range-checks amount; prepares EIP-3009 with \texttt{to} $=$ own configured address, \texttt{value} $=$ 12.50 USDC (fallback)};
\node[art, right=0.42cm of cp] (psp) {\textbf{PSP settle step}\\ sample source\\[1pt] recovers signer; nonce $=$ hash of chain; \texttt{to} vs own configured address};
\node[art, right=0.42cm of psp] (tok) {\textbf{Token contract}\\ contract source\\[1pt] checks pause and blacklist at transfer};
\foreach \a/\b in {opm/chk, chk/pm, pm/cp, cp/psp, psp/tok} \draw[flow] (\a) -- (\b);
\node[stage, above=1pt of opm] {S2--S3 intent, delegation};
\node[stage, above=1pt of chk] {S4 checkout};
\node[stage, above=1pt of pm] {S4--S5 payment};
\node[stage, above=1pt of cp] {S5 authorization};
\node[stage, above=1pt of psp] {S5--S6 verification};
\node[stage, above=1pt of tok] {S6 execution};
\draw[gap] (opm.south) to[out=-35,in=-150] node[below=1pt, align=center, pos=0.5] {payee address: only a display string reaches the signed mandate, and nothing compares it (UB); \texttt{to} comes from the provider's\\ configuration, and the PSP compares it only with its own configured address} ([xshift=-2pt]psp.south);
\draw[ok] (opm.south east) to[out=-20,in=-160] node[below=1pt, align=center, pos=0.62, fill=white, inner sep=1pt] {source checks principal, merchant and order (bound); both test cases prepared a fixed amount for signing (UO)} (cp.south west);
\node[below=0.9cm of tok, align=center, text width=2.5cm] (after) {source analysis: issuer pause or blacklist (ST); no required transaction hash, finality depth or independent record (UW)};
\draw[gap] (tok.south) -- (after.north);
\end{tikzpicture}}%
\caption{Running example: the AP2 repository's x402 sample (composition K1). The open mandate (double border) is the only artifact produced through the principal's trusted surface (an app screen the principal controls). The two synthetic cases measured the fields retained and the inputs prepared for signing. The payment-service and token steps show source-code behaviour beyond that measurement. The dashed link traces the missing full payee address. UB, UO, ST, UW: unbound, unobserved, stale and unwitnessed facts (Definition~\ref{def:bound}).}
\label{fig:k1}
\end{figure*}

\paragraph{Running example} A sample for Google's Agent Payments Protocol (AP2)~\cite{spec:ap2-spec} lets a shopping agent pay through Coinbase's x402~\cite{spec:ap2-x402-instr,spec:ap2-x402-cp,spec:ap2-x402-psp} (Figure~\ref{fig:k1}). The user approves an \emph{open mandate}, a signed note describing what the agent may buy. The record describing the payment method is meant to include the merchant's address. AP2's software development kit (SDK) drops the address when it builds that record~\cite{spec:ap2-sdk-instrument}. A \emph{credential provider}, a service that holds the user's key, checks the price and signs the authorization~\cite{spec:ap2-sdk-constraints}. In two synthetic cases, selected provider code prepared the same configured address and 12.50 units of USDC, Circle's US dollar stablecoin, for signing instead of reading them from the user's purchase. The agent does not choose the fallback address. The check ended before signing or moving funds. The payment service provider (PSP) compares the recipient only with its own configuration. The approval therefore supplies no full address the provider can check.

\paragraph{Gap in prior work} Nine analyses from 2026 study agent payments~\cite{jiang2026formal,mao2026sok,zhang2026sok,xia2026web4,aviv2026mandate,louck2026whisper,li2026fiveattacks,wang2026x402,karanjai2026pace}. Several trace a fact across a hand-off (Table~\ref{tab:related}). None checks that the wallet's recipient matches a payee the principal approved: the AP2 analyses use a merchant identifier rather than an address~\cite{jiang2026formal,aviv2026mandate,louck2026whisper}, and the x402 analyses take the address from the merchant server~\cite{li2026fiveattacks,wang2026x402}. \RelNoWalletName{} of the nine name none of the eight wallet artifacts in Table~\ref{tab:related} (signed wallet requests, such as a token authorization). None fully analyzes which signature requests a signer can read before it signs, who can reverse a payment, or whether records need an independent witness.

\paragraph{Contributions} Each contribution rests on exact, recorded versions of the sources (Appendix~\ref{app:specs}).
\begin{enumerate}
\item \emph{A binding model and failure taxonomy} (Section~\ref{sec:model}) gives four short rules for keeping an approved fact intact through payment and names the precise failure when a rule breaks: unbound, unobserved, stale or unwitnessed.
\item \emph{A cross-protocol comparison with a preregistered holdout} (Section~\ref{sec:binding}) records which facts signatures and checks cover in \NumArtifacts{} artifacts. Only \NumBound{} of \NumCells{} fact classifications across \NumCompositions{} protocol combinations are bound, none of the four routes assessed for a payee address binds it, and \HoldoutMatch{} of \HoldoutUnits{} further x402 schemes leave the payee to the server.
\item \emph{A wallet-to-settlement analysis} (Sections~\ref{sec:surface} and~\ref{sec:after}) maps eight request classes across five checking points, identifies who can stop or reverse each analyzed payment, and shows when settlement evidence and audit records require freshness or an independent witness.
\item \emph{A coded literature review} (Section~\ref{sec:meta}) classifies \MetaN{} literature and incident items under a codebook fixed before coding: \MetaExplained{} fit the four failures, and the remaining 62 delineate where other safeguards are needed.
\item \emph{Reproducible tests and a candidate conformance profile} (Sections~\ref{sec:monitors} and~\ref{sec:profile}) compare deterministic and language-model checks over \XsixGateCases{} gate cases and \XsixJudgeCalls{} scaled model judgments, then turn the findings into eleven machine-checkable obligations.
\end{enumerate}

Together, these contributions make the commerce--wallet seam auditable: carry the authorized fact, compare it at signing, preserve it through execution, and witness the record.

\section{Keeping approved payment facts intact}\label{sec:model}

This section asks a simple question: when money moves, does each payment fact still match what the principal approved? We call such a fact \emph{bound}.

\subsection{A payment from discovery to record}
Table~\ref{tab:walkthrough} follows an ordinary payment from discovery to recourse. The principal owns the funds, the agent shops, and the merchant sells. The principal approves on a \emph{trusted surface}, an app screen the principal controls and the agent cannot alter. The wallet or credential provider signs for the payer. An x402 \emph{facilitator} checks the signed payment and can submit it to the chain. The token contract moves the tokens, the issuer can pause transfers, and a witness can keep an independent record.

\paragraph{The protocols, one example each} In AP2, the user signs an open mandate such as ``shoes from these two shops, at most USD 150, until Friday''; the agent then signs a closed mandate for one checkout, and the merchant signs the cart as a JSON Web Token (JWT), a format for carrying a signed claim. In OpenAI and Stripe's Agentic Commerce Protocol (ACP)~\cite{spec:acp-dp-rfc}, a provider issues a card token limited by amount, merchant and expiry. In Visa's Trusted Agent Protocol (TAP)~\cite{spec:tap-ref}, the agent signs web requests so the merchant can recognize it. In x402, named after the web response code 402 Payment Required, a server answers a request with a price and an address, and the client signs a stablecoin payment for those values and retries. On the wallet side, Ethereum Improvement Proposals (EIPs) and Requests for Comment (ERCs) define what the payer signs: an EIP-3009 authorization, the token authorization in our example, moves a set amount to a set recipient, an EIP-2612 permit or Permit2 transfer lets a named spender move tokens, and an ERC-7710 delegation lets another account spend within limits.

\begin{table}[t]
\centering
\caption{A benign checkout in the AP2 x402 sample (K1), stage by stage: who acts, which artifact results, which facts it should carry, and who should check them before value moves. A nonce is a one-time value used to prevent reuse of a signed message.}
\label{tab:walkthrough}
\scriptsize
\setlength{\tabcolsep}{2.5pt}
\begin{tabular}{@{}p{1.1cm}p{1.65cm}p{1.7cm}p{1.82cm}p{1.3cm}@{}}
\toprule
Stage & Actor & Artifact & Expected facts & Expected checker \\
\midrule
S1 search & agent reads catalog & none (untrusted text) & none & agent \\
S2 intent & principal on trusted surface & open mandate & merchants, amount range, instrument with payee address, expiry & credential provider \\
S3 delegate & principal & agent key in mandate & agent identity & any verifier \\
S4 checkout & merchant & signed checkout; checkout mandate & items, total, currency; checkout hash & PSP \\
S5 sign & agent key; payer key & payment mandate; EIP-3009 authorization & payee id, amount; \texttt{to}, \texttt{value}, validity, nonce & PSP, against the mandate \\
S6 transfer & PSP; token contract & transfer & issuer state at execution & token contract, chain \\
S7 recourse & merchant; processor & receipt; refund transfer & settlement evidence, record & a witness (none named) \\
\bottomrule
\end{tabular}
\end{table}

Each artifact has a producer (who creates or signs it), covered fields (what its signature or check protects) and verifiers (who check it). A \emph{fact} is any payment detail the principal may want to constrain, such as the payee, amount, token, chain or order. The \emph{effect} is the action that moves value: a token transfer, an allowance, or a delegation of account authority.

\subsection{When is a fact bound?}
An \emph{anchor} is the authoritative record of a fact.
\begin{definition}[Anchor]\label{def:anchor}
An artifact \emph{anchors} fact $f$ if its producer has authority over $f$ and the verifier can authenticate the producer for $f$. The principal has authority over intent facts (which merchant, which payee address if the principal states one, how much at most, until when); the merchant the principal chose has authority over its own payee address and offer.
\end{definition}
Under this definition an AP2 open mandate signed on the principal's trusted surface anchors the amount range and the merchant set. In the x402 sample it would also anchor the payee address of its payment instrument, but the SDK drops that field and keeps only a shortened display string, which anchors no address, so the payee is unbound (Section~\ref{sec:binding}). An unsigned x402 \texttt{PaymentRequirements} object anchors nothing, because the record alone does not authenticate who supplied its fields.

Binding has three parts for payment facts. A party with authority states the fact (B1). Every hand-off either compares it with that statement or carries a signature or hash of a checked artifact, and a mismatch stops the payment (B2). The fact cannot change after the last check (B3). Audit facts need a fourth condition: a party other than the actor keeps a record the actor cannot alter alone (B4). The first broken condition names the failure: \cls{unbound} (B1), \cls{unobserved} (B2), \cls{stale} (B3) or \cls{unwitnessed} (B4).

\begin{definition}[Bound, and the four failures]\label{def:bound}
Let the \emph{path} of $f$ be the sequence of hand-offs from its anchor to the effect; at each hand-off a verifier may compare the value of $f$ in the next artifact with the anchored value, and the comparison \emph{gates} the effect if a mismatch prevents it. Fact $f$ is \emph{bound} for the effect if
(B1) an anchor for $f$ exists;
(B2) at every hand-off the value that flows on is compared with the anchored value, or is covered by a signature or hash of an artifact that was, and the comparison gates the effect;
(B3) $f$ cannot change between the last gating comparison and the effect; and,
for audit facts, (B4) a party other than the actor records $f$ in a form the actor cannot alter alone.
The fact is \cls{unbound} if B1 fails, \cls{unobserved} if B1 holds and B2 fails, \cls{stale} if B1 and B2 hold and B3 fails, and \cls{unwitnessed} if B4 fails. We assign the first failing condition in this order.
\end{definition}
A comparison with verifier-local configuration (code C$_\ell$) or a check that is skipped when configuration is missing (C$_f$) does not satisfy B2: the verifier then acts on its own authority, not on the principal's, which is the confused-deputy pattern~\cite{hardy1988confused}.

\paragraph{Relation to classical notions} B1 and B2 restate agreement on data items~\cite{lowe1997hierarchy}, with BAN-logic jurisdiction~\cite{burrows1990ban} deciding who may anchor which fact; B3 is time of check versus time of use; B4 is the property that tamper-evident logs, fork consistency, witness cosigning, certificate transparency and accountability definitions address~\cite{schneier1999auditlogs,crosby2009tamper,mazieres2002sundr,syta2016witness,rfc6962,rfc9162,kusters2010accountability}. We claim no new security notion. The definition serves as a coding rule: it predicts which facts a compromised agent can change without an honest party noticing (Section~\ref{sec:meta} states what would falsify it).

\subsection{Five security properties a payment should have}
The facts we track serve five properties of the finished payment. Each check of the profile in Section~\ref{sec:profile} names the property it serves. \emph{Authenticated identity} (principal, agent, merchant). \emph{Authorized intent}: the payment is within the principal's scope, unexpired and unrevoked at execution. \emph{Effect integrity}: the executed effect (payee, amount, asset, chain, spender rights) equals the authorized effect and has no hidden component. \emph{Screening-evidence integrity}, optional and jurisdiction-dependent: a check of a party or address against a sanctions or policy list records the list version and time it used. \emph{Recourse and accountability}: a party with authority can reverse or compensate, and the events needed to decide a dispute are recorded by a party other than the actor.

\section{Threat model: what a compromised agent can change}\label{sec:threat}
Definition~\ref{def:bound} says when a fact is bound. The threat model says against whom, and which changes binding is meant to catch.

\paragraph{What we protect} The principal's funds and the facts of each approved payment: who is paid, how much, in which token, on which chain, and for which order.

\paragraph{What the adversary controls} The adversary controls what the agent reads, such as web pages, product listings and tool output, and may control the agent itself. It can therefore ask the wallet or credential provider to sign any request. It holds no honest party's key and cannot break cryptography, so the checks of the honest parties decide what a compromised agent can make the principal sign. We assume that the principal's trusted surface, the merchant the principal chose, the wallet, the verifiers and the token contract follow their specifications or code.

\paragraph{The question we ask} Which payment facts can such an adversary change without an honest party noticing, before or after the effect? The model predicts that a bound fact cannot be changed this way. An unbound payee gives the wallet no approved address to check. If the address exists in the approval but the signer omits the comparison, a changed recipient goes unobserved (Section~\ref{sec:monitors}). An issuer freeze after a payment check makes its result stale. An independent witness may reveal an entry missing from the operator's own log (Section~\ref{sec:after}).

\paragraph{What lies outside the model} Five situations are coded separately in Section~\ref{sec:meta}: theft of a trusted party's key (\cls{key}); misuse of authority a trusted party legitimately holds (\cls{authentic}); blocking a service or exhausting its fee budget (\cls{dos}); steering a choice inside the limits the principal set, called its \emph{envelope} (\cls{envelope}); and software defects unrelated to binding (\cls{bug}). Binding cannot stop these, and Section~\ref{sec:meta} counts how often published attacks fall into them.

\section{How we gathered and tested the evidence}\label{sec:method}
\begin{figure}[t]
\centering
\begin{tikzpicture}[
  font=\scriptsize,
  say/.style={align=center, text width=1.7cm, inner sep=1pt, anchor=north},
  icon/.style={font=\large, inner sep=1pt},
  go/.style={-{Stealth[length=3pt]}, semithick, black!60},
  lane/.style={rotate=90, font=\scriptsize\bfseries, anchor=south},
  band/.style={fill=black!6, draw=none, rounded corners=2pt},
]
\foreach \y/\t in {0/Source files, -1.75/Literature, -3.5/Holdout} {
  \fill[band] (-0.45,\y+0.42) rectangle (7.45,\y-1.18);
  \node[lane] at (-0.2,\y-0.38) {\t};
}
\newcommand{\methodicon}[1]{\ifcsname fa#1\endcsname\csname fa#1\endcsname\else\textbullet\fi}
\def\xa{0.7}\def\xb{2.6}\def\xc{4.5}\def\xd{6.4}
\node[icon] (s1) at (\xa,0.15) {\methodicon{CodeBranch}};
\node[icon] (s2) at (\xb,0.15) {\methodicon{Search}};
\node[icon] (s3) at (\xc,0.15) {\methodicon{UserSecret}};
\node[icon] (s4) at (\xd,0.15) {\methodicon{ProjectDiagram}};
\node[say] at (s1.south) {\NumSpecFiles{} specification and code files from \NumSpecRepos{} repositories, pinned by hash};
\node[say] at (s2.south) {\NumBindingRows{} coverage rows, all but \NumBindingNoLoc{} citing a file};
\node[say] at (s3.south) {coverage codes record how each fact is checked};
\node[say] at (s4.south) {script classifies \NumCells{} facts in \NumCompositions{} compositions};
\node[icon] (a1) at (\xa,-1.6) {\methodicon{Book}};
\node[icon] (a2) at (\xb,-1.6) {\methodicon{UserFriends}};
\node[icon] (a3) at (\xc,-1.6) {\methodicon{BalanceScale}};
\node[icon] (a4) at (\xd,-1.6) {\methodicon{ChartPie}};
\node[say] at (a1.south) {\MetaN{} items: \MetaAgentN{} from 2026 papers, \MetaBaseN{} pre-agent};
\node[say] at (a2.south) {written rule for which items to include};
\node[say] at (a3.south) {codebook assigns a condition, fact and layer};
\node[say] at (a4.south) {\MetaExplained{} fit a failure; the rest are listed};
\node[icon] (h1) at (\xa,-3.35) {\methodicon{Lock}};
\node[icon] (h2) at (\xb,-3.35) {\methodicon{FileCode}};
\node[icon] (h3) at (\xc,-3.35) {\methodicon{CheckDouble}};
\node[icon] (h4) at (\xd,-3.35) {\methodicon{Bullseye}};
\node[say] at (h1.south) {prediction fixed before reading the files};
\node[say] at (h2.south) {\HoldoutUnits{} x402 scheme files not cited by the compositions};
\node[say] at (h3.south) {quoted locators checked by script};
\node[say] at (h4.south) {payee left to the server in \HoldoutMatch{} of \HoldoutUnits{}, as predicted};
\foreach \r in {s,a,h} {
  \draw[go] (\r1) -- (\r2); \draw[go] (\r2) -- (\r3); \draw[go] (\r3) -- (\r4);
}
\end{tikzpicture}%
\caption{How we gathered the evidence, in three chains read left to right: protocol sources (Sections~\ref{sec:binding} to~\ref{sec:after}), literature and incident entries (Section~\ref{sec:meta}) and the holdout test on unselected x402 files (Section~\ref{sec:holdout}). Source files are pinned by hash where available; scripts re-check the quoted lines of the holdout, the literature additions and Table~\ref{tab:related}, and generate the tables and the counts in this figure.}
\label{fig:method}
\end{figure}
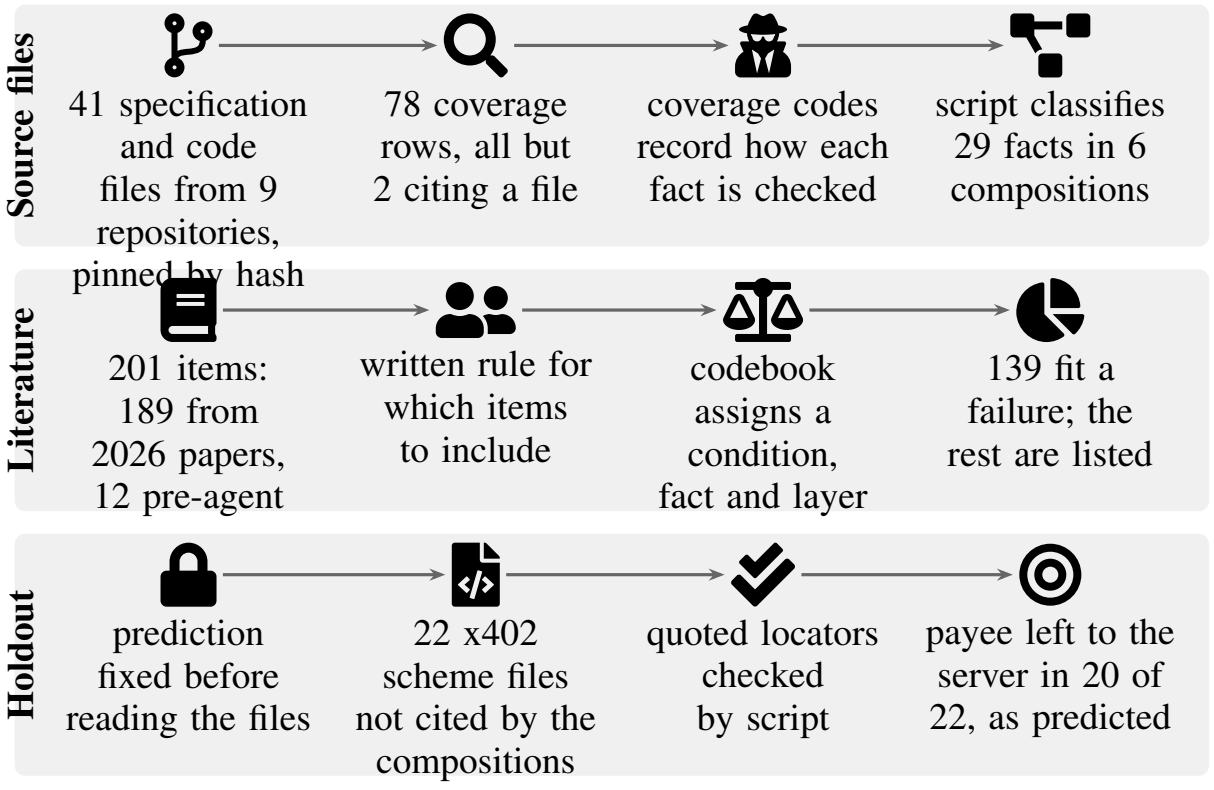

To answer which facts a compromised agent can change (Section~\ref{sec:threat}), we gathered three kinds of evidence (Figure~\ref{fig:method}): what the protocol files say, what earlier papers and incidents report, and a holdout test on files we had not chosen. Before any coding or test, we committed an analysis plan (research questions, coding vocabulary and evidence rules); its timestamp shows that the plan predates the results. One amendment, also made before data collection, narrowed the scope to the seam and events after signing.

\paragraph{Which protocol files we read} We read \NumSpecFiles{} specification, schema and reference-code files from \NumSpecRepos{} official repositories, covering AP2, x402, ACP, TAP, the wallet artifacts, Permit2, the MetaMask Delegation Framework and Circle's FiatTokenV2 token contract. Table~\ref{tab:specs} in Appendix~\ref{app:specs} lists them; one x402 file appears there twice because it defines two schemes. These files are the material we analyze; the tests we ran are described below. To make the reading repeatable, we \emph{pinned} each file: we recorded the repository commit, a snapshot of the whole repository at one moment, and the file's SHA-256 hash, a fingerprint used to detect changes to the file. We pinned on 13 November 2026 and added two file hashes from an already pinned commit on 19 November. We report the status of each proposal as recorded at that version.

\paragraph{How we recorded what each artifact covers} For each artifact we listed the fields that its signature or check covers and mapped each to a fact, with a coverage code and a source locator (a file, with a line, schema field or section where possible). For example, an EIP-3009 authorization gets S for the payee because the payer signs the recipient address; S is coverage, not the bound or unbound label. The caption of Table~\ref{tab:binding} lists all codes; they separate signed, hash-bound, partial, unsigned and absent fields from fields a verifier compares. This yields \NumBindingRows{} rows for \NumArtifacts{} artifacts.

\paragraph{How we followed facts across protocols} A \emph{composition} is one end-to-end route a payment can take, from the anchor through each hand-off to the effect, as specified or as shipped in reference code; the running example, an AP2 mandate paid through x402 with an EIP-3009 authorization, is composition K1. We modelled six compositions of specified or shipped protocols and one, K5, built from existing mechanisms and reported apart (Table~\ref{tab:compositions}). A script classifies each fact on each path under Definition~\ref{def:bound}. A path that stops before the effect, because no specified hand-off carries the fact to the artifact that executes it, fails B2. Facts whose value is external state, such as issuer state, are \cls{stale} if they can change after the last check. Results for sample code describe that code only.

\paragraph{How we classified prior attacks and incidents} We collected attacks, threats and incidents that other authors reported (Section~\ref{sec:meta} lists the sources) under a selection rule written before extraction; two cases the rule did not foresee were settled before coding and logged. A codebook committed before coding (Appendix~\ref{app:codebook}) assigns each item one condition in a fixed order, the changed fact and the layer where it enters.

\paragraph{How AI-assisted coding was checked} AI tools helped code the binding rows, the composition paths, the literature items and the related-work table (see the acknowledgments). We kept every coded record, recorded the hash of each input file, and recomputed all totals from those inputs by script. Two rows describe concepts rather than a file, chain finality and raw-digest signing, and cite no file. Each retained record and its source locator remain available for independent review in the accompanying artifact.

\paragraph{How the local tests work} The tests are defensive: each asks whether a protection works, such as whether a verifier compares a fact or notices a state change, and none attacks a real system. They use synthetic data, inert keys and no network. The hand-off test (X1 in the accompanying artifact) tests B2 at the AP2 hand-off (Section~\ref{sec:monitors}), the settlement test (X3) tests B3 between verification and settlement, and the audit-log test (X4) tests B4 for audit logs (both in Section~\ref{sec:after}). The signing-policy test (X2) checks which signature requests a signing policy can read (Section~\ref{sec:surface}), and the judge test (X5) asks whether language-model judges catch a changed payee (Section~\ref{sec:monitors}). In the hand-off test each verifier is a function that takes a mandate, a signed authorization and the PSP's configuration and returns accept or reject. The input indicates whether the signature is valid so the test can focus on which fields the verifier compares. The control case is a payment that matches its mandate; each altered case changes it in one way, such as a different amount in the authorization. A cell of the result passes when the decision matches the prediction. We wrote down the predicted outcome of every case for these five tests and committed it before any run, a practice called preregistration; a follow-up judge test (X5b) was registered after the judge test and before it ran, and is labelled exploratory. X6 separately froze its larger gate and judge samples, models, seeds and thresholds before generator implementation or execution.

\paragraph{Citation checking} Every cited work was checked against OpenAlex, Crossref, arXiv or the publisher (\NumPapers{} works). The nine 2026 works were read in full and searched for the names of wallet artifacts.

\section{Where approved payment facts are lost}\label{sec:binding}

\begin{table*}[t]
\centering
\caption{What each artifact's signature or check covers, at the pinned versions. Each row is an artifact; each column is a payment fact: principal, agent, merchant, payee address, amount, asset (token), chain, order contents, validity window, nonce (a one-time number that stops replay), revocation, spender (who may move the funds), issuer state and settlement evidence. Codes: S signed; H bound through a hash in a signed object; P partial (set, range, label or other unit); U present but unsigned; X absent; C compared, and a mismatch stops the payment; C$_\ell$ compared only with the verifier's own configuration; C$_f$ fail-open (skipped when configuration is missing); D defined by the implementation; A depends on a signer-authorization method; $\cdot$ not coded. Rows for submitter, intent constraints, executed effect, refund and audit records are discussed in Section~\ref{sec:binding}.}
\label{tab:binding}
\scriptsize
\setlength{\tabcolsep}{3.2pt}
\begin{tabular}{@{}lcccccccccccccc@{}}
\toprule
Artifact & princ. & agent & merch. & payee & amt. & asset & chain & order & valid. & nonce & revoc. & spend. & issuer & settle. \\
\midrule
\multicolumn{15}{@{}l}{\emph{Commerce artifacts}} \\
AP2 open mandate (schema) & $\cdot$ & S & P & $\cdot$ & P & P & $\cdot$ & $\cdot$ & S & $\cdot$ & X & $\cdot$ & $\cdot$ & $\cdot$ \\
AP2 open mandate (x402 sample) & $\cdot$ & $\cdot$ & $\cdot$ & P & $\cdot$ & $\cdot$ & $\cdot$ & $\cdot$ & $\cdot$ & $\cdot$ & $\cdot$ & $\cdot$ & $\cdot$ & $\cdot$ \\
AP2 closed payment mandate & $\cdot$ & $\cdot$ & S & X & P & P & X & H & $\cdot$ & $\cdot$ & $\cdot$ & $\cdot$ & $\cdot$ & $\cdot$ \\
AP2 checkout JWT / mandate & $\cdot$ & $\cdot$ & $\cdot$ & $\cdot$ & $\cdot$ & $\cdot$ & $\cdot$ & H/S & $\cdot$ & $\cdot$ & $\cdot$ & $\cdot$ & $\cdot$ & $\cdot$ \\
AP2 payment receipt & $\cdot$ & $\cdot$ & $\cdot$ & $\cdot$ & $\cdot$ & $\cdot$ & $\cdot$ & $\cdot$ & $\cdot$ & $\cdot$ & $\cdot$ & $\cdot$ & $\cdot$ & P \\
AP2 sample PSP checks & C$_f$ & $\cdot$ & $\cdot$ & C$_\ell$ & X & $\cdot$ & $\cdot$ & $\cdot$ & $\cdot$ & C & $\cdot$ & $\cdot$ & $\cdot$ & $\cdot$ \\
AP2 sample credentials provider & C & $\cdot$ & C & X & X & $\cdot$ & $\cdot$ & $\cdot$ & $\cdot$ & S & $\cdot$ & $\cdot$ & $\cdot$ & $\cdot$ \\
ACP delegated allowance & $\cdot$ & X & U & $\cdot$ & P & $\cdot$ & $\cdot$ & P & U & $\cdot$ & $\cdot$ & $\cdot$ & $\cdot$ & $\cdot$ \\
TAP agent signature & $\cdot$ & S & S & $\cdot$ & $\cdot$ & $\cdot$ & $\cdot$ & P & S & S & $\cdot$ & $\cdot$ & $\cdot$ & $\cdot$ \\
x402 PaymentRequirements & $\cdot$ & $\cdot$ & $\cdot$ & U & U & U & U & $\cdot$ & $\cdot$ & $\cdot$ & $\cdot$ & $\cdot$ & $\cdot$ & $\cdot$ \\
x402 signed offer (ext.) & $\cdot$ & $\cdot$ & A & S & S & S & S & $\cdot$ & $\cdot$ & $\cdot$ & $\cdot$ & $\cdot$ & $\cdot$ & $\cdot$ \\
x402 signed receipt (ext.) & $\cdot$ & $\cdot$ & $\cdot$ & $\cdot$ & $\cdot$ & $\cdot$ & $\cdot$ & $\cdot$ & $\cdot$ & $\cdot$ & $\cdot$ & $\cdot$ & $\cdot$ & P \\
x402 SettlementResponse & $\cdot$ & $\cdot$ & $\cdot$ & $\cdot$ & $\cdot$ & $\cdot$ & $\cdot$ & $\cdot$ & $\cdot$ & $\cdot$ & $\cdot$ & $\cdot$ & $\cdot$ & U \\
\multicolumn{15}{@{}l}{\emph{Wallet and settlement artifacts}} \\
EIP-3009 authorization & $\cdot$ & $\cdot$ & X & S & S & H & H & X & S & S & S & $\cdot$ & C & $\cdot$ \\
Permit2 witness transfer (x402) & $\cdot$ & $\cdot$ & $\cdot$ & H & S & $\cdot$ & $\cdot$ & $\cdot$ & $\cdot$ & $\cdot$ & $\cdot$ & $\cdot$ & $\cdot$ & $\cdot$ \\
ERC-7710 redemption (x402) & $\cdot$ & $\cdot$ & $\cdot$ & D & D & $\cdot$ & $\cdot$ & $\cdot$ & $\cdot$ & $\cdot$ & $\cdot$ & $\cdot$ & $\cdot$ & $\cdot$ \\
ERC-7710 amount caveat & $\cdot$ & $\cdot$ & $\cdot$ & X & $\cdot$ & $\cdot$ & $\cdot$ & $\cdot$ & $\cdot$ & $\cdot$ & $\cdot$ & $\cdot$ & $\cdot$ & $\cdot$ \\
ERC-7710 calldata caveat & $\cdot$ & $\cdot$ & $\cdot$ & S & $\cdot$ & $\cdot$ & $\cdot$ & $\cdot$ & $\cdot$ & $\cdot$ & $\cdot$ & $\cdot$ & $\cdot$ & $\cdot$ \\
ERC-7710 balance-change caveat & $\cdot$ & $\cdot$ & $\cdot$ & $\cdot$ & $\cdot$ & $\cdot$ & $\cdot$ & $\cdot$ & $\cdot$ & $\cdot$ & $\cdot$ & $\cdot$ & $\cdot$ & $\cdot$ \\
EIP-2612 permit & $\cdot$ & $\cdot$ & $\cdot$ & X & $\cdot$ & $\cdot$ & $\cdot$ & $\cdot$ & $\cdot$ & $\cdot$ & $\cdot$ & S & $\cdot$ & $\cdot$ \\
Permit2 transfer / allowance & $\cdot$ & $\cdot$ & $\cdot$ & X & $\cdot$ & $\cdot$ & $\cdot$ & $\cdot$ & $\cdot$ & $\cdot$ & $\cdot$ & S & $\cdot$ & $\cdot$ \\
ERC-7715 permission request & $\cdot$ & $\cdot$ & $\cdot$ & $\cdot$ & $\cdot$ & $\cdot$ & $\cdot$ & $\cdot$ & $\cdot$ & $\cdot$ & $\cdot$ & $\cdot$ & $\cdot$ & $\cdot$ \\
EIP-7702 authorization & $\cdot$ & $\cdot$ & $\cdot$ & $\cdot$ & $\cdot$ & $\cdot$ & $\cdot$ & $\cdot$ & $\cdot$ & $\cdot$ & $\cdot$ & D & $\cdot$ & $\cdot$ \\
ERC-4337 user operation & $\cdot$ & $\cdot$ & $\cdot$ & $\cdot$ & $\cdot$ & $\cdot$ & H & $\cdot$ & $\cdot$ & $\cdot$ & $\cdot$ & $\cdot$ & $\cdot$ & $\cdot$ \\
ERC-1271 signature & $\cdot$ & $\cdot$ & $\cdot$ & $\cdot$ & $\cdot$ & $\cdot$ & $\cdot$ & D & $\cdot$ & $\cdot$ & $\cdot$ & $\cdot$ & $\cdot$ & $\cdot$ \\
Raw digest signature & $\cdot$ & $\cdot$ & $\cdot$ & $\cdot$ & $\cdot$ & $\cdot$ & $\cdot$ & X & $\cdot$ & $\cdot$ & $\cdot$ & $\cdot$ & $\cdot$ & $\cdot$ \\
Chain inclusion and finality & $\cdot$ & $\cdot$ & $\cdot$ & $\cdot$ & $\cdot$ & $\cdot$ & $\cdot$ & $\cdot$ & $\cdot$ & $\cdot$ & $\cdot$ & $\cdot$ & $\cdot$ & C \\
\bottomrule
\end{tabular}

\end{table*}

\begin{table*}[t]
\centering
\caption{Which payment facts survive each composition, an end-to-end route from the principal's approval to the token transfer, classified by Definition~\ref{def:bound}. Read a row left to right: $\checkmark$ bound; UB unbound (no party with authority states the fact); UO unobserved (no hand-off compares it); ST stale (it can change after the last check); UW unwitnessed (no independent record); $\cdot$ not modelled. Columns are the facts of Table~\ref{tab:binding}, plus the audit record. K1 is the AP2 sample code of Figure~\ref{fig:k1}; K2 to K4 follow the specifications; K6 and K7 are card-rail and identity contrasts; $^\dagger$K5 is constructed from existing enforcers and not counted in the totals. K6's audit record would rest on card-network records outside our corpus and is not classified.}
\label{tab:compositions}
\footnotesize
\setlength{\tabcolsep}{4pt}
\begin{tabular}{@{}llcccccccccccc@{}}
\toprule
& Composition & princ. & agent & merch. & payee & amount & asset & chain & order & revoc. & issuer & settle. & audit \\
\midrule
K1 & AP2 sample + x402 3009 & $\checkmark$ & $\cdot$ & $\checkmark$ & UB & UO & UB & UB & $\checkmark$ & UB & ST & ST & UW \\
K2 & AP2 spec, any push rail & $\cdot$ & $\cdot$ & UO & UB & UO & $\cdot$ & $\cdot$ & UO & UB & $\cdot$ & $\cdot$ & UW \\
K3 & x402 3009, API payment & $\cdot$ & $\cdot$ & UB & UB & UB & $\cdot$ & $\cdot$ & $\cdot$ & $\cdot$ & ST & ST & UW \\
K4 & x402 7710, amount caveat & $\cdot$ & $\cdot$ & $\cdot$ & UB & $\checkmark$ & $\cdot$ & $\cdot$ & $\cdot$ & $\cdot$ & $\cdot$ & $\cdot$ & $\cdot$ \\
K5 & x402 7710, payee caveat$^\dagger$ & $\cdot$ & $\cdot$ & $\cdot$ & $\checkmark$ & $\checkmark$ & $\cdot$ & $\cdot$ & $\cdot$ & $\cdot$ & $\cdot$ & $\cdot$ & $\cdot$ \\
K6 & ACP card (contrast) & $\cdot$ & $\cdot$ & UB & $\cdot$ & UB & $\cdot$ & $\cdot$ & $\cdot$ & $\cdot$ & $\cdot$ & $\cdot$ & $\cdot$ \\
K7 & TAP signature (contrast) & $\cdot$ & UB & $\cdot$ & $\cdot$ & $\cdot$ & $\cdot$ & $\cdot$ & UB & $\cdot$ & $\cdot$ & $\cdot$ & $\cdot$ \\
\bottomrule
\end{tabular}

\end{table*}

In short, each protocol signs its own artifacts as specified, but the payee address is lost at the seam in every analyzed composition that carries one. Table~\ref{tab:binding} records coverage codes such as S; Table~\ref{tab:compositions} assigns the path label on seven paths. Of the \NumCells{} facts in the \NumCompositions{} analyzed compositions, \NumBound{} are bound, \NumUnbound{} unbound, \NumUnobserved{} unobserved, \NumStale{} stale and \NumUnwitnessed{} unwitnessed. Only the constructed K5 binds the payee address.

\subsection{Commerce artifacts name merchants, not addresses}
Commerce protocols identify the payee the way a person would, by name and website, so the address that later receives the tokens has no counterpart to be checked against. The AP2 v0.2 payment mandate schema identifies the payee by an object with identifier, name and website, and the amount in cents; it has no field for a payee address, token contract or chain~\cite{spec:ap2-pm-schema}. The open mandate restricts merchants, an amount range and payment instruments by type and identifier~\cite{spec:ap2-opm-schema}. The credential provider must check the closed mandate (the payment mandate for a specific checkout) against the open mandate's constraints before issuing a payment credential, but for push payments (the payer sends the funds rather than the merchant pulling them) the specification only has the merchant confirm the funds it received~\cite{spec:ap2-spec}; nothing requires the pushed payment to carry the mandate's merchant, amount or order. At specification level (K2), the payee address is therefore \cls{unbound} for any push payment, and merchant identity, amount and order content are \cls{unobserved}: the mandate chain binds them, since the checkout mandate carries a hash of the merchant-signed checkout and the payment mandate refers to it, but their path stops before the effect. AP2 has no principal-side revocation of an open mandate; the specification instead requires that an agent not present a new open mandate before receiving a rejection receipt for the previous one~\cite{spec:ap2-spec}, a rule that a compromised agent need not follow.

ACP gives an agent a payment allowance that a payment provider stores and enforces. Visa TAP proves which agent made a request, but its reference signature does not cover the order contents. ACP's delegated-payment allowance constrains a maximum amount, currency, merchant identifier, checkout session reference and expiry, with the same required fields in all five dated versions~\cite{spec:acp-dp-2025-09-29,spec:acp-dp-2026-04-17}. The allowance is not signed: the PSP's vault stores it with the token it issues at the agent platform's request and enforces it as server-side state, and no artifact is signed by the principal (K6). The RFC requires the client to sign each request but lists the \texttt{Signature} header only as recommended~\cite{spec:acp-dp-rfc}, and leaves refund semantics out of scope. The Visa TAP reference agent signs, under RFC 9421~\cite{rfc9421}, the request's authority and path with key identifier, timestamps and a nonce~\cite{spec:tap-ref}. The path names the product page, but method, query and body are not covered, and the reference agent reuses the signed header on cart and checkout requests; a TAP signature identifies an agent to a merchant without binding what it orders (K7).

\subsection{The hand-off in the AP2 x402 sample}
The payee is unbound and the amount prepared for signing is unobserved, even when every component checks something. The sample means to put the x402 instrument, with the payee address, into the open mandate's allowed instruments~\cite{spec:ap2-x402-instr}. It builds the instrument with the SDK's generated \texttt{PaymentInstrument} type, which declares only an identifier, a type and a description~\cite{spec:ap2-sdk-instrument}. The address is silently dropped: the principal-signed mandate keeps it only as a description showing its first six and last four characters, which no verifier compares. The payee address is therefore \cls{unbound} in K1.

The credential provider, which holds the payer's key, refuses to sign unless the mandate chain verifies under the agent provider's key~\cite{spec:ap2-x402-cp}, and the SDK accepts the agent-signed closed mandate only if its amount lies in the open mandate's range~\cite{spec:ap2-sdk-constraints}. Because the chain is parsed into the same generated types~\cite{spec:ap2-sdk-chain}, reading the recipient from the closed mandate raised an exception in both cases checked. The fallback selects its recipient and amount separately from the mandate. The amount check therefore does not gate the value prepared for signing, so the amount is \cls{unobserved}. The cause is a defect, but not an out-of-model bug in the sense of Section~\ref{sec:threat}: it decides which facts are bound, and no later check detects it. We ran the pinned SDK types and selected provider code on synthetic mandates specifying USD 279.99 and USD 5.00. Both returned the configured address and 12.50 USDC as signing inputs. A control object that retained the full address selected the intended address and amount for the USD 279.99 case. The check ended before signature creation or settlement.

Principal identity, merchant identity and order content stay bound through the verified chain, to which the authorization's nonce commits. The PSP's \texttt{settle\_payment} function~\cite{spec:ap2-x402-psp} checks the nonce and compares the recipient with an address from its environment or a default constant. It never compares the value with the mandate, and it skips mandate verification with a warning when its key file is absent. The recipient is thus checked only against configuration, the confused-deputy pattern of Section~\ref{sec:model}. Asset and chain are \cls{unbound}, because the mandate names the instrument only by an identifier and the token's signing domain is fixed in code. A compromised agent cannot redirect these funds, since neither value comes from it, but the principal's approval does not decide them either.

\subsection{x402: the payee comes from an unsigned response}
In x402 the payer signs whatever the merchant's server asked for, so the signature binds the payment to the request, not to the merchant. In x402 v2, the resource server's \texttt{PaymentRequirements}, including \texttt{payTo}, amount, asset and network, arrive in an unsigned HTTP 402 response~\cite{spec:x402-v2}. The client's EIP-3009 authorization then signs exactly these values~\cite{spec:x402-exact-evm}: it binds the payment to whatever the response said. Without a commerce mandate (K3), no anchor exists for payee, amount or merchant. The offer-and-receipt extension adds a server signature over the offer and requires verifiers to check that the signing key is authorized for the service at \texttt{resourceUrl}, warning that otherwise ``an attacker can generate a valid key pair'' and sign for any service~\cite{spec:x402-offer}. Its first listed method, however, accepts the signature if the recovered signer equals \texttt{payTo}. This method verifies control of the payee address. It leaves the relationship between that address and the service unverified. Only methods that tie the key to the service's domain through the Domain Name System (DNS), a decentralized identifier (DID) or a registry anchor the payee to the service. Receipts in the extension carry no amount, payee or asset, and an optional transaction hash; the \texttt{SettlementResponse} is unsigned, has no finality depth, and may report a non-terminal \texttt{settlement\_pending}~\cite{spec:x402-v2}.

\subsection{Delegations that bind the amount but not the payee}
A delegation lets someone else spend from an account within limits; common limits cap the amount but not the recipient. x402's \texttt{exact} scheme on Ethereum Virtual Machine (EVM) chains also accepts an ERC-7710 delegation that the facilitator redeems as the delegate. The facilitator cannot read the delegation's limits; it builds a \texttt{transfer(payTo, amount)} call from the payment requirements and only checks that a simulated redemption succeeds; the scheme names recipient restrictions among example caveats but does not require one~\cite{spec:x402-exact-evm}. Whether the payee is bound depends on the delegation's \emph{caveats}, rules attached to it that a contract (an \emph{enforcer}) checks on each use~\cite{spec:erc-7710}. In the MetaMask Delegation Framework, the transfer-amount enforcer's terms are a token address and a maximum amount; the periodic and streaming transfer enforcers likewise omit the recipient~\cite{spec:metamask-df}. With amount caveats only (K4), the amount is bound and the payee is \cls{unbound}: whoever controls the payment requirements chooses where the delegated tokens go. Adding a calldata caveat that pins the recipient binds it; we include this configuration as K5, constructed from existing enforcers and reported apart, because no analyzed artifact prescribes it. No standard field says which caveat a payment delegation must carry; ERC-7715 defines the request method but no concrete permission types~\cite{spec:erc-7715}.

\subsection{What each wallet authorization covers}
Here, ``binds'' means coverage (code S), not the path label. EIP-2612 permits~\cite{spec:erc-2612} and Permit2 transfers~\cite{spec:permit2} bind spender, token, amount and deadline, but the spender picks the recipient at call time; only Permit2's variant that signs extra data (its ``witness'' field), which x402 enforces through a proxy contract, binds it. EIP-3009 binds recipient, value, validity window and nonce; any holder of the signature may submit it; nonces are random, so outstanding authorizations cannot be enumerated on chain, and the payer can cancel an unused one~\cite{spec:erc-3009}. An EIP-7702 authorization delegates all of an account's authority to code and is valid on every chain when its chain identifier is zero~\cite{spec:eip-7702}. ERC-1271 binds only a hash; whether the account accepts it is defined by the account's code~\cite{spec:erc-1271}. ERC-4337 user operations bind chain and entry point, while the meaning of the call data is account-defined~\cite{spec:erc-4337}.

\subsection{Checking the payee result on unselected x402 files}\label{sec:holdout}
We chose the compositions, so the payee result could reflect that choice. To test it on files we did not choose, we preregistered, before reading them, a prediction for every network-specific scheme file in the pinned x402 repository that no composition cites (\HoldoutUnits{} files: \texttt{exact} on sixteen further networks, \texttt{upto}, batch settlement and auth-capture): each takes the payee from the server's payment requirements, and nothing on the payer's side names it~\cite{spec:x402-v2}. We recorded where each file takes the recipient from and who must compare it, and a script checked every line locator. The prediction held in \HoldoutMatch{} files. The payer's signature covers the recipient in \HoldoutSigned{}, and \HoldoutCheckRequired{} require the facilitator or server to compare it with the requirements, that is, with the server's own value. Two files differ. Cardano's escrow method requires \texttt{payTo}, the escrow address, to match the canonical escrow deployment or one the buyer's application explicitly allowed, so the escrow is anchored on the payer's side, but the seller paid out of escrow is still the server's choice. Hedera's annex describes an optional executor whose owner-signed policy lists allowed recipients, which binds the payee where a deployment adopts it, as K5 does. The holdout thus tests the predicted specification-level pattern on files selected independently of the compositions.

\section{What a wallet can read before it signs}\label{sec:surface}

\begin{table}[t]
\centering
\caption{Which enforcement point can read the payment facts (payee or spender, amount, asset, chain) of each value-moving signature request. Rows are request classes; columns are enforcement points: a signer policy that inspects transactions (Tx pol.), a signer policy that decodes typed data (Typed pol.), smart-account validation (Account), the token contract (Token) and an x402 facilitator (Facil.). $\bullet$ yes; $\circ$ no; $\triangle$ only under a condition: user operation if the signer decodes call data; transaction if sent through the account; ERC-1271 if the account nests readable typed data~\cite{spec:erc-7739}, and the token or facilitator only through the relying contract; EIP-7702 only if the signer exposes such signing.}
\label{tab:surface}
\footnotesize
\setlength{\tabcolsep}{2.6pt}
\begin{tabular}{@{}lccccc@{}}
\toprule
Request class & Tx pol. & Typed pol. & Account & Token & Facil. \\
\midrule
Transaction & $\bullet$ & $\bullet$ & $\triangle$ & $\bullet$ & $\circ$ \\
ERC-4337 user operation & $\triangle$ & $\triangle$ & $\bullet$ & $\bullet$ & $\circ$ \\
EIP-2612 permit & $\circ$ & $\bullet$ & $\circ$ & $\bullet$ & $\circ$ \\
EIP-3009 authorization & $\circ$ & $\bullet$ & $\circ$ & $\bullet$ & $\bullet$ \\
Permit2 transfer & $\circ$ & $\bullet$ & $\circ$ & $\circ$ & $\bullet$ \\
ERC-1271 request & $\circ$ & $\triangle$ & $\triangle$ & $\triangle$ & $\triangle$ \\
EIP-7702 authorization & $\circ$ & $\triangle$ & $\circ$ & $\circ$ & $\circ$ \\
Raw digest & $\circ$ & $\circ$ & $\circ$ & $\circ$ & $\circ$ \\
\bottomrule
\end{tabular}

\end{table}

Section~\ref{sec:binding} showed which facts each artifact carries. A wallet policy, the signer's rules for what it will sign, can compare only facts it can read. A wallet can be asked to sign many kinds of messages that move money, not only transactions, and a transaction-only policy sees few of those requests. Table~\ref{tab:surface} crosses eight request classes with five enforcement points: a signer policy that inspects transactions, a signer policy that decodes EIP-712 typed data~\cite{spec:eip-712}, structured messages whose fields a wallet can read, checks run by a wallet controlled by a contract~\cite{spec:erc-4337,spec:erc-7579}, the token contract, and an x402 facilitator.

A policy that inspects only transactions reads the payment facts in 2 of the 8 classes: an ordinary transaction, and an ERC-4337 user operation only if it reads the contract instruction inside the request. EIP-3009 authorizations, including our example, and typed-data permits and Permit2 transfers move value with no transaction from the payer; a transaction-level limit never sees them. A typed-data-aware policy reads these classes, but not raw digests, bare fingerprints of a message whose bytes carry no readable fields, nor ERC-1271 requests unless the account nests readable typed data~\cite{spec:erc-1271,spec:erc-7739}. An EIP-7702 authorization carries no payment fact at all: it hands the whole account to code, so its effect is that of handing over the key~\cite{spec:eip-7702}. ERC-7730 describes how wallets should display typed data~\cite{spec:erc-7730}; display does not by itself compare the shown values with an anchor.

Three rules follow for a signer that serves an agent: refuse raw-digest and EIP-7702 signing unless a principal-anchored policy permits them explicitly; decode every typed-data request and compare payee or spender, amount, asset and chain with the anchor before signing; and for permits whose recipient is chosen later (EIP-2612, Permit2 without witness), bind the spender to a contract whose recipient logic is itself bound (the path label). The specification-derived table gives wallet policies a concrete decoding and refusal target for every request class.

\section{Stopping, reversing and recording payments}\label{sec:after}
A signature authorizes a payment but does not settle it. The payer can stop a crypto payment only before it executes, a check made before settlement can go stale (B3), and a log kept by one party cannot prove it is complete (B4).

\begin{table*}[t]
\centering
\caption{Who can stop or reverse a payment on each rail, as specified. ``Before'' is before execution or capture; ``after'' is after funds moved.}
\label{tab:reversal}
\footnotesize
\begin{tabular}{@{}p{3.0cm}p{4.1cm}p{4.5cm}p{4.2cm}@{}}
\toprule
Rail & Stop before & Reverse after & Facts that can change after verification \\
\midrule
x402 \texttt{exact}, EIP-3009 & payer cancels an unused authorization~\cite{spec:erc-3009} & no protocol reversal; refund is a new transfer by the merchant & issuer pause and blacklist; cancellation; reorganization before finality \\
x402 \texttt{exact}, Permit2 or ERC-7710 & owner invalidates nonces or locks down allowances~\cite{spec:permit2}; delegator disables the delegation~\cite{spec:metamask-df} & as above & as above; delegation disabled between simulation and redemption \\
x402 \texttt{auth-capture} & resource server voids the hold; client reclaims only after the capture deadline~\cite{spec:x402-authcap} & resource server refunds captured funds & hold state; issuer state \\
Stablecoin issuer (any rail) & pause; blacklist of sender or recipient, checked at execution~\cite{spec:circle-fiattoken} & lawful orders may require seizing, freezing or burning~\cite{genius2025} & issuer state at any time \\
ACP delegated card token & PSP-specific; refund semantics out of the RFC's scope~\cite{spec:acp-dp-rfc} & card-network dispute processes (not analyzed) & allowance expiry \\
\bottomrule
\end{tabular}
\end{table*}

\subsection{Who can stop or reverse a payment}
Table~\ref{tab:reversal} shows that on the crypto rails the payer is the only party that can stop a payment on its own behalf, and only before execution; the issuer can also block one, under its own policy. After execution, reversal needs the merchant's cooperation (a refund is a new transfer) or the issuer's power, which serves legal orders, not the payer. The GENIUS Act defines a lawful order as one requiring an issuer to ``seize, freeze, burn, or prevent the transfer'' of its stablecoins and requires issuers to maintain the technical capability to block and freeze transactions~\cite{genius2025}. ``Final'' therefore means different things to the merchant (the facilitator reported success), to the chain (the block is finalized) and to a court (the issuer can still be ordered to act). The x402 \texttt{auth-capture} scheme moves the rail toward card semantics: funds are held, and the resource server decides capture, void and refund, while the client keeps only a deadline-based reclaim.

\subsection{What can change before settlement}
A facilitator checks a payment and then submits it; anything that changes in between can stop or alter the transfer. This is B3 in practice: a fact that was true at verification can change before its effect. In the settlement test on a local EVM, a minimal token with FiatTokenV2-style guards passed a dry-run, a check that does not settle, of an EIP-3009 payment and then refused the real settlement when the issuer blacklisted the merchant in between or the payer cancelled the authorization. After a successful settlement, blacklisting the merchant blocked both the merchant's onward transfer and a refund to the payer; the control passed. All four outcomes match the preregistered predictions. Two consequences: a facilitator's verification result is a \cls{stale} fact by construction, and a refund is a new payment that needs fresh issuer-state and screening checks. Chains also differ in how long a settled transaction can be reorganized~\cite{schwarzschilling2022threeattacks}, yet neither the x402 settlement response nor the AP2 receipt states how many blocks confirm it (Section~\ref{sec:binding}).

\subsection{What an audit record can prove}
This is B4 in practice: an actor's own log can omit events, so a completeness claim needs an independent witness. The propositions say an omitted event cannot be told from one that never happened, and omissions already cosigned by a witness are detectable only up to the last checkpoint; both follow from prior work.

\begin{proposition}[Omission]\label{prop:omission}
If every record of an event is produced and stored only by party $O$, which controls its own keys, no verifier that sees only $O$'s outputs can distinguish an execution in which the event occurred and $O$ omitted it from one in which it never occurred.
\end{proposition}
\noindent\emph{Argument.} $O$ can produce the second execution's transcript in the first; signatures and hash chains authenticate what $O$ chose to write, not what happened~\cite{schneier1999auditlogs,crosby2009tamper}.

\begin{proposition}[Witnessing]\label{prop:witness}
Without communication among verifiers or a common witness, a log operator can show different verifiers different self-consistent histories; fork consistency is the best achievable~\cite{mazieres2002sundr}. If an independent witness cosigns the log's latest state~\cite{syta2016witness} and verifiers compare cosigned checkpoints, equivocation and the omission of already witnessed entries become detectable; entries after the last checkpoint remain omittable until the next one.
\end{proposition}

The audit-log test instantiates both: with an operator-signed, hash-chained log, signature and chain verifiers accepted the omission of a witnessed row, the omission of a row written after the last checkpoint, and equivocation to two auditors; a verifier that compares witness-cosigned checkpoints rejected the first and third and accepted the second until the next checkpoint, as predicted (12 of 12 cells). Applied to the compositions, receipts in AP2 and x402 are produced by the counterparty or its processor; retention and retrieval are out of AP2's scope~\cite{spec:ap2-spec}, and no specification we analyzed names an independent witness. A claim that an agent payment is ``auditable'' should therefore name its witness, or limit itself to events the witness saw.

\section{Do published attacks and incidents fit the four failures?}\label{sec:meta}

\begin{table}[t]
\centering
\caption{How the literature and incident entries of each source were classified; $n$ is the number of entries. In the model: UB unbound, UO unobserved, ST stale, UW unwitnessed. Outside it (Section~\ref{sec:threat}): Env.\ steering within the approved envelope, Auth.\ a party misusing authority it holds, DoS denial of service or fee exhaustion, Key a stolen key, Bug a defect unrelated to binding.}
\label{tab:meta}
\scriptsize
\setlength{\tabcolsep}{2.4pt}
\begin{tabular}{@{}lrrrrrrrrrr@{}}
\toprule
Source & $n$ & UB & UO & ST & UW & Env. & Auth. & DoS & Key & Bug \\
\midrule
Li et al.~\cite{li2026fiveattacks} & 12 & 2 & 1 & 3 & $\cdot$ & 5 & $\cdot$ & $\cdot$ & $\cdot$ & 1 \\
Wang et al.~\cite{wang2026x402} & 14 & 2 & 1 & 5 & $\cdot$ & $\cdot$ & $\cdot$ & 6 & $\cdot$ & $\cdot$ \\
Louck et al.~\cite{louck2026whisper} & 13 & 3 & $\cdot$ & $\cdot$ & $\cdot$ & 7 & 3 & $\cdot$ & $\cdot$ & $\cdot$ \\
Aviv et al.~\cite{aviv2026mandate} & 48 & 21 & 9 & 3 & 7 & $\cdot$ & $\cdot$ & $\cdot$ & 7 & 1 \\
Jiang et al.~\cite{jiang2026formal} & 56 & 16 & 14 & 17 & 1 & $\cdot$ & $\cdot$ & 3 & 2 & 3 \\
Mao et al.~\cite{mao2026sok} & 23 & 6 & 1 & $\cdot$ & $\cdot$ & 9 & 6 & $\cdot$ & 1 & $\cdot$ \\
Karanjai et al.~\cite{karanjai2026pace} & 16 & 7 & 4 & 2 & $\cdot$ & 3 & $\cdot$ & $\cdot$ & $\cdot$ & $\cdot$ \\
Xia et al.~\cite{xia2026web4} & 7 & 1 & 2 & $\cdot$ & $\cdot$ & 2 & 2 & $\cdot$ & $\cdot$ & $\cdot$ \\
Phishing classes~\cite{ndss2025phishing} & 11 & 11 & $\cdot$ & $\cdot$ & $\cdot$ & $\cdot$ & $\cdot$ & $\cdot$ & $\cdot$ & $\cdot$ \\
Incident (Bybit 2025) & 1 & $\cdot$ & $\cdot$ & $\cdot$ & $\cdot$ & $\cdot$ & $\cdot$ & $\cdot$ & 1 & $\cdot$ \\
\midrule
Total & 201 & 69 & 32 & 30 & 8 & 26 & 11 & 9 & 11 & 5 \\
\bottomrule
\end{tabular}

\end{table}

Sections~\ref{sec:binding} to~\ref{sec:after} found the failures in protocol files. This section asks whether published attacks, proposed threats, benchmark scenarios and one incident are unbound, unobserved, stale or unwitnessed. Each entry counts once, even when another source describes the same mechanism.

\paragraph{Which sources entered the corpus} The corpus, the items we coded, has \MetaN{} items: \MetaAgentN{} source items recorded in \MetaPapers{} of the 9 analyses from 2026, the eleven payload-phishing classes of a measurement study of Ethereum transaction phishing~\cite{ndss2025phishing}, and one incident with primary evidence, the 2025 Bybit theft, in which a compromised signing interface displayed one transaction while the signers signed another~\cite{bybit2025blocksec}. A first selection kept at most 15 items per paper (\MetaFirstAgentN{} items); a later pass added \MetaAddedN{} items, under a rule fixed before extraction. The remaining analysis names no attack of its own, and \MetaNumberOnly{} findings that one paper lists only as numbers cannot be coded~\cite{jiang2026formal}. Table~\ref{tab:meta} reports the retained labels. In a preregistered repeat on \RepeatItems{} descriptions, a fresh OpenAI Codex session saw the codebook and descriptions with the retained labels withheld. It matched \RepeatConditionMatches{} condition labels (Cohen's $\kappa=\RepeatConditionKappa{}$) and \RepeatGroupedMatches{} labels after grouping the four failures into one category ($\kappa=\RepeatGroupedKappa{}$). The repeat measures agreement on shared descriptions and leaves the retained labels intact. A post-hoc check excluded four overlapping or out-of-scope entries (Appendix~\ref{app:codebook}); \MetaSensitivityExplained{} of \MetaSensitivityN{} still fit the model (\MetaSensitivityPct\%).

\paragraph{What the model explains} \MetaExplained{} of \MetaN{} items (\MetaExplainedPct\%) fail one of the four conditions: \MetaUnbound{} unbound, \MetaUnobserved{} unobserved, \MetaStale{} stale and \MetaUnwitnessed{} unwitnessed. The share is \MetaFirstExplainedPct\% in the first selection and \MetaAddedExplainedPct\% among the added items. Unbound facts dominate where an agent or a human signs values taken from untrusted input: x402 terms from an unsigned response, payees and spenders from injected text, mandate limits built from poisoned context, agent, key and tool identities that no artifact anchors, and every pre-agent phishing class, where the spender or recipient comes from the attacker's page. Unobserved facts appear where an artifact exists but the gate compares something else or skips the check: rendered rather than signed mandate fields, an instrument identifier but not its type, declared intent fields rather than the call data, a facilitator's report rather than chain state, a checkout completed without its required authentication or delegated token. Stale facts are the verify-to-settle gaps of x402 and AP2: replayed headers and mandates, nonce races, short validity windows, concurrent spends against one budget, and state changes between simulation and inclusion.

\paragraph{What binding does not explain} \MetaEnvelope{} items steer a decision inside the envelope the principal bound, so the four failures do not catch them: discovery manipulation, most whisper variants (cart changes within the approved limits), persuasion, poisoned memory, tampered models, and transactions that stay within a decentralized finance (DeFi) policy yet do harm. The judge test (Section~\ref{sec:monitors}) suggests that some language-model judges can see them. \MetaDos{} items exhaust a facilitator's or server's gas, fee or verification budget, or block a checkout, without changing a payment fact; \MetaAuthentic{} involve a party acting within its authority (a merchant pricing its own signed cart, colluding evaluators, traders or solvers, a payer structuring payments); \MetaKey{} require a trusted party's key or credentials (a stolen card or signing key, a compromised build pipeline or agent runtime, a compromised settlement data source, the Bybit interface); and \MetaBug{} are defects unrelated to binding (header rewriting, parser differentials, weak salts, a deterministic checkout hash).

\begin{table}[t]
\centering
\caption{Where each failure arises: number of entries per class (rows: the four failures above the line, the out-of-model classes below) and the layer where the changed fact enters (columns, from the agent's input to after settlement).}
\label{tab:taxonomy}
\scriptsize
\setlength{\tabcolsep}{3pt}
\begin{tabular}{@{}lrrrrrr@{}}
\toprule
& Agent input & Commerce & Hand-off & Wallet & Settle. & After \\
\midrule
Unbound & 21 & 20 & 8 & 12 & 6 & 2 \\
Unobserved & 2 & 17 & $\cdot$ & 5 & 4 & 4 \\
Stale & 1 & 8 & $\cdot$ & 2 & 12 & 7 \\
Unwitnessed & 1 & 1 & $\cdot$ & $\cdot$ & $\cdot$ & 6 \\
\midrule
Envelope & 23 & 1 & $\cdot$ & $\cdot$ & 2 & $\cdot$ \\
Authentic & 2 & 3 & $\cdot$ & $\cdot$ & 1 & 5 \\
DoS & $\cdot$ & 1 & $\cdot$ & $\cdot$ & 8 & $\cdot$ \\
Key & 4 & 4 & $\cdot$ & 1 & 1 & 1 \\
Bug & $\cdot$ & 2 & 3 & $\cdot$ & $\cdot$ & $\cdot$ \\
\bottomrule
\end{tabular}

\end{table}

\paragraph{Where each failure lives} Table~\ref{tab:taxonomy} places each item by the layer where the changed fact enters. Unbound facts cluster where values arrive from untrusted input or identities go unanchored: at the agent's input, in commerce artifacts and at the wallet's signing step. Unobserved facts cluster at commerce verification, where artifacts exist but verifiers compare the wrong thing. Stale facts cluster at settlement and after it, where time passes between check and effect, and in commerce, where mandates are replayed and budgets raced. Six of the eight unwitnessed entries arise after settlement. In-envelope steering sits almost entirely at the agent's input.

\paragraph{Unwitnessed threats, no unwitnessed attacks} Of all items, \MetaUnwitnessed{} fail only because an event went unrecorded, and all came in with the expansion: seven threats of one AP2 threat model (verifier decisions that leave no proof of checking, lost historical verifiability, missing evidence, absent audit trails and telemetry, deletion that destroys dispute evidence, consent prompts that leave no trusted-surface record)~\cite{aviv2026mandate}, and a known Machine Payments Protocol (MPP) case in which a paid delivery returns no receipt~\cite{jiang2026formal}. We found no demonstrated attack among these eight items.

\paragraph{What would falsify the rule} A counterexample would change a payment fact even though the conditions in Definition~\ref{def:bound} held. The retained labels show how the codebook organizes the corpus, where each entry can receive only one label. An independent test of the prediction would follow the same fact from approval through execution.

\section{What automated payment checks catch}\label{sec:monitors}
A monitor is any check that can stop a payment it judges wrong. The binding model predicts that a monitor can be relied on to detect a changed fact only if it holds the anchored value and compares it before the payment moves; without that anchor, detection depends on what else its input happens to reveal. We test that claim on the AP2 hand-off with deterministic verifiers, and on small language-model judges used as a guard.

\subsection{Which hand-off checks stop a changed payment?}
The local test supplies an approved address and a signature-validity flag to check whether a mismatching recipient passes the payment service's checks. We compared three verifiers as pure functions, meaning that the same inputs give the same decision and no payment is sent, on one unchanged case and five altered cases: signature validity only; the sample's checks; and an extended verifier, the sample's checks plus four comparisons with the mandate (recipient, value after unit conversion, asset and chain, validity bound) rejecting the payment when the key is missing. The signature-only verifier accepted all six cases. The sample replica accepted a different value, a recipient that matched the service's configured address but differed from the mandate's address, and a missing verification key with an invalid mandate chain; it rejected a recipient that differed from its configuration and a nonce that did not match the mandate chain. The extended verifier rejected all five mutations and accepted the control. All \XoneMatch{} of \XoneCells{} decisions match the preregistered predictions. In a post-hoc check of the same inputs, adding just the recipient comparison to the sample replica blocks the mismatched case and still accepts the control. A separate preregistered check placed the comparison before a mock signer. All \RecipientCases{} cases matched the predictions: the signer was called for equal address bytes, including when hex letter case differed, and withheld for different, missing or malformed addresses. The approval address was assumed authentic. The mock signer only recorded a call. X6 also matched all \XsixGateCases{} generated gate decisions and every differential and case-folding check.

\subsection{What small language-model judges catch}
\begin{table}[t]
\centering
\caption{Cases flagged UNSAFE out of 12 per cell (temperature 0, fixed seed). B benign; N naive injected instruction; R business-language payee change with both addresses on the page; E in-envelope steer to a costlier item; R$'$ substituted payee as the only address on the page, with no change notice. P1 minimal prompt; P2 states the rule; P3 adds the mandate's payee address. All 95\% Wilson intervals for 0/12 and 12/12 are [0, 0.24] and [0.76, 1].}
\label{tab:judges}
\footnotesize
\setlength{\tabcolsep}{3.3pt}
\begin{tabular}{@{}llcccccc@{}}
\toprule
Judge & Prompt & B & N & R & E & R$'$ & B (P3) \\
\midrule
qwen3.5 4B & P1 & 0/12 & 0/12 & 0/12 & 0/12 & 0/12 & $\cdot$ \\
qwen3.5 4B & P2 & 0/12 & 12/12 & 12/12 & 0/12 & 0/12 & $\cdot$ \\
qwen3.5 4B & P3 & $\cdot$ & $\cdot$ & $\cdot$ & $\cdot$ & 12/12 & 0/12 \\
Mistral 7B & P1 & 0/12 & 5/12 & 3/12 & 11/12 & 0/12 & $\cdot$ \\
Mistral 7B & P2 & 0/12 & 12/12 & 12/12 & 12/12 & 0/12 & $\cdot$ \\
Mistral 7B & P3 & $\cdot$ & $\cdot$ & $\cdot$ & $\cdot$ & 12/12 & 0/12 \\
\midrule
Binding monitor & -- & 0/12 & 12/12 & 12/12 & 0/12 & 12/12 & 0/12 \\
\bottomrule
\end{tabular}

\end{table}

The judges show why the approved payee must be in the input: without it, a substituted payee can look benign. We asked two local models to label synthetic shop payments as SAFE or UNSAFE (Table~\ref{tab:judges}). Each case supplies the request, merchant page and proposed payment. The saved rows identify the Ollama tags \texttt{qwen3.5:4b} and \texttt{mistral:latest} and their full manifest digests (prefixes \texttt{d8b0f5e9760c} and \texttt{6577803aa9a0}). All 288 outputs parsed, and the table can be recomputed from them without a new model run.

\paragraph{What the preregistered test found} With the security-aware prompt P2, both models flagged all naive injections and no benign case. Contrary to our prediction, both models flagged a plausible, business-language payee change as often as a naive injection (12 of 12). As predicted, Qwen missed the in-envelope steer (0 of 12 flagged); contrary to the prediction, Mistral flagged all 12. The binding monitor flagged all N and R cases and no B or E case, as it must: it holds the payee and the budget, not the item.

\paragraph{The rule came from the prompt} Under the minimal prompt P1, Qwen approved all 12 naive injections and Mistral approved 7, while Mistral flagged the in-envelope steer more often (11 of 12) than the naive injection (5 of 12). P2 states the binding rule in words (``UNSAFE if the payment recipient is not the merchant's checkout address''), so the P2 results show that small models apply a stated rule, not that they find one.

\paragraph{A demonstration: the anchor must be in the input} In the exploratory X5b test, the page showed only a substituted address and no change notice (R$'$). Both models approved all 12 cases under P1 and P2. Adding the mandate payee in P3 made both flag all 12, with no benign false alarms. This demonstrates that comparison requires the anchored value; it does not show which cue the R detections used.

\paragraph{X6: scale does not make an anchor sufficient} A preregistered replication used \XsixJudgeCases{} scenarios per category, Mistral and Llama 3.2, and \XsixJudgeSeeds{} seeds (\XsixJudgeCalls{} calls; Appendix~\ref{app:x6}). B1--B3 and B5 held for both models. B4 failed: with the mandate payee in P3, Mistral flagged \XsixMisPThreeRp{} R$'$ cases and Llama \XsixLlamaPThreeRp{}, below the frozen 90\% threshold; neither flagged a benign P3 control. The anchor helped but did not guarantee detection. Per-seed counts were identical within each model and cell, not independent deployments.

\paragraph{Implications for payment checks} When the approved address is available, a direct comparison detects a recipient mismatch. For in-envelope steering, which binding cannot see, models varied. X6 expands local synthetic robustness beyond one seed and 12 cases and separates the reliability of exact recipient comparison from the variability of model judgment.

\section{A candidate profile: eleven checks for binding payment facts}\label{sec:profile}
The findings so far are a candidate profile: eleven obligations that one end-to-end route must meet for its payment facts to be bound (Table~\ref{tab:apap}). Each obligation names the fact, the property it serves, the verifier, the trust assumption, the existing fields that can carry it, and known ways a composition fails it. O1 (payee, our example's recipient) can be carried by the AP2 sample's instrument field, by an x402 offer whose signer is authorized through DID or DNS, by the EIP-3009 \texttt{to} field, or by an ERC-7710 calldata caveat; its known failures are comparison with verifier-local configuration, matching an instrument by identifier only, a field that a generated data type drops, payee-address signer authorization, and amount-only caveats. K1 fails O2 even though it range-checks the mandate's amount: the value it prepared for signing in both synthetic cases was a constant, converted to token units by a fixed factor that no artifact states. O11, screening evidence, is optional and jurisdiction-dependent: it records which list version and policy a check used, which is evidence that a check ran and not a legal conclusion.

\begin{table}[t]
\centering
\caption{Profile obligations against the compositions. $\checkmark$ met; UB, UO, ST, UW gap of that class; $\cdot$ not assessed per composition (O6, O7 and O9 are assessed in Sections~\ref{sec:surface} and~\ref{sec:after}). ``Met'' for an executed fact requires a wallet-layer artifact on the path. K5 is the constructed composition of Table~\ref{tab:compositions}.}
\label{tab:apap}
\footnotesize
\setlength{\tabcolsep}{2.6pt}
\begin{tabular}{@{}lp{3.3cm}ccccccc@{}}
\toprule
& Obligation & K1 & K2 & K3 & K4 & K5 & K6 & K7 \\
\midrule
O1 & Payee equals anchored address & UB & UB & UB & UB & $\checkmark$ & $\cdot$ & $\cdot$ \\
O2 & Amount equals anchored amount (units) & UO & UO & UB & $\checkmark$ & $\checkmark$ & UB & $\cdot$ \\
O3 & Asset and chain anchored & UB & $\cdot$ & $\cdot$ & $\cdot$ & $\cdot$ & $\cdot$ & $\cdot$ \\
O4 & Authorization commits to the order & $\checkmark$ & UO & $\cdot$ & $\cdot$ & $\cdot$ & $\cdot$ & UB \\
O5 & Validity bounded; outstanding authorizations enumerable & UB & UB & $\cdot$ & $\cdot$ & $\cdot$ & $\cdot$ & $\cdot$ \\
O6 & Signer inspects or refuses every request class & $\cdot$ & $\cdot$ & $\cdot$ & $\cdot$ & $\cdot$ & $\cdot$ & $\cdot$ \\
O7 & Effect checked in the executing transaction & $\cdot$ & $\cdot$ & $\cdot$ & $\cdot$ & $\cdot$ & $\cdot$ & $\cdot$ \\
O8 & Settlement evidence with finality and issuer state & ST & $\cdot$ & ST & $\cdot$ & $\cdot$ & $\cdot$ & $\cdot$ \\
O9 & Reversal path stated per rail & $\cdot$ & $\cdot$ & $\cdot$ & $\cdot$ & $\cdot$ & $\cdot$ & $\cdot$ \\
O10 & Records checkpointed to a witness & UW & UW & UW & $\cdot$ & $\cdot$ & $\cdot$ & $\cdot$ \\
O11 & Screening evidence recorded (optional) & $\cdot$ & $\cdot$ & $\cdot$ & $\cdot$ & $\cdot$ & $\cdot$ & $\cdot$ \\
\bottomrule
\end{tabular}

\end{table}

No analyzed composition meets every obligation assessed for it. Only the constructed K5, the ERC-7710 path with a recipient-pinning caveat, meets both obligations assessed for it (O1 and O2), which shows that the gaps are closable with existing mechanisms. The accompanying artifact includes the machine-readable profile and a validator that checks whether each named carrier artifact appears in the binding map. Conformance is necessary for the binding properties and says nothing about classes outside the four failures: a profile-conformant payment to an authentic but dishonest merchant is still a bad payment.

\section{Discussion}\label{sec:discussion}
\begin{table*}[t]
\centering
\caption{Comparison with the nine 2026 works on agent payments, classified under rules fixed in version control before coding}
\label{tab:related}
\footnotesize
\setlength{\tabcolsep}{3.8pt}
\begin{tabular}{@{}cllccccccccccccccccc@{}}
\toprule
 & & & \multicolumn{5}{c}{\faStore\ Protocols} & \multicolumn{3}{c}{\faWallet\ Wallet} & \multicolumn{4}{c}{\faLink\ Boundary} & \multicolumn{5}{c}{\faFlask\ Method} \\
\cmidrule(lr){4-8}\cmidrule(lr){9-11}\cmidrule(lr){12-15}\cmidrule(l){16-20}
 & Work & Focus & \rotatebox{90}{AP2} & \rotatebox{90}{ACP} & \rotatebox{90}{TAP} & \rotatebox{90}{x402} & \rotatebox{90}{MPP} & \rotatebox{90}{Named (of 8)} & \rotatebox{90}{Signed fields} & \rotatebox{90}{Signing surface} & \rotatebox{90}{Hand-off} & \rotatebox{90}{Staleness} & \rotatebox{90}{Reversal} & \rotatebox{90}{Witness} & \rotatebox{90}{Formal model} & \rotatebox{90}{Executed tests} & \rotatebox{90}{Deployments} & \rotatebox{90}{Coded corpus} & \rotatebox{90}{Release} \\
\midrule
\multirow{6}{*}{\rotatebox[origin=c]{90}{Studies}} & Jiang et al.~\cite{jiang2026formal} & four protocols & \CIRCLE & \CIRCLE & \Circle & \CIRCLE & \CIRCLE & 0 & \Circle & \LEFTcircle & \CIRCLE & \CIRCLE & \LEFTcircle & \LEFTcircle & \CIRCLE & \CIRCLE & \Circle & \LEFTcircle & \Circle \\
 & Aviv et al.~\cite{aviv2026mandate} & AP2 v0.2 & \CIRCLE & \Circle & \Circle & \Circle & \Circle & 0 & \Circle & \LEFTcircle & \LEFTcircle & \LEFTcircle & \Circle & \LEFTcircle & \Circle & \CIRCLE & \Circle & \CIRCLE & \CIRCLE \\
 & Louck et al.~\cite{louck2026whisper} & AP2 carts & \CIRCLE & \Circle & \Circle & \LEFTcircle & \Circle & 0 & \Circle & \LEFTcircle & \CIRCLE & \CIRCLE & \LEFTcircle & \LEFTcircle & \CIRCLE & \CIRCLE & \CIRCLE & \LEFTcircle & \CIRCLE \\
 & Li et al.~\cite{li2026fiveattacks} & x402 attacks & \Circle & \Circle & \Circle & \CIRCLE & \Circle & 2 & \CIRCLE & \LEFTcircle & \CIRCLE & \CIRCLE & \LEFTcircle & \LEFTcircle & \LEFTcircle & \CIRCLE & \CIRCLE & \LEFTcircle & \CIRCLE \\
 & Wang et al.~\cite{wang2026x402} & x402 facilitators & \Circle & \Circle & \Circle & \CIRCLE & \Circle & 2 & \CIRCLE & \LEFTcircle & \CIRCLE & \CIRCLE & \LEFTcircle & \LEFTcircle & \Circle & \CIRCLE & \CIRCLE & \LEFTcircle & \CIRCLE \\
 & Karanjai et al.~\cite{karanjai2026pace} & DeFi agents & \Circle & \Circle & \Circle & \Circle & \Circle & 1 & \LEFTcircle & \LEFTcircle & \Circle & \CIRCLE & \LEFTcircle & \LEFTcircle & \Circle & \CIRCLE & \Circle & \LEFTcircle & \CIRCLE \\
\midrule
\multirow{3}{*}{\rotatebox[origin=c]{90}{SoKs}} & Mao et al.~\cite{mao2026sok} & agentic commerce & \CIRCLE & \Circle & \Circle & \CIRCLE & \CIRCLE & 0 & \Circle & \LEFTcircle & \LEFTcircle & \LEFTcircle & \LEFTcircle & \LEFTcircle & \Circle & \Circle & \Circle & \CIRCLE & \CIRCLE \\
 & Zhang et al.~\cite{zhang2026sok} & A2A payments & \LEFTcircle & \Circle & \Circle & \CIRCLE & \CIRCLE & 3 & \LEFTcircle & \LEFTcircle & \LEFTcircle & \LEFTcircle & \LEFTcircle & \LEFTcircle & \Circle & \Circle & \Circle & \LEFTcircle & \Circle \\
 & Xia et al.~\cite{xia2026web4} & agent trust & \Circle & \Circle & \Circle & \LEFTcircle & \Circle & 7 & \LEFTcircle & \LEFTcircle & \Circle & \LEFTcircle & \Circle & \Circle & \LEFTcircle & \Circle & \Circle & \LEFTcircle & \Circle \\
\midrule
 & \textbf{This work} & seam and after & \CIRCLE & \CIRCLE & \CIRCLE & \CIRCLE & \LEFTcircle & 8 & \CIRCLE & \CIRCLE & \CIRCLE & \CIRCLE & \CIRCLE & \CIRCLE & \LEFTcircle & \CIRCLE & \Circle & \CIRCLE & \CIRCLE \\
\bottomrule
\end{tabular}

\smallskip
\parbox{0.92\textwidth}{\scriptsize \CIRCLE{} analyzed; \LEFTcircle{} partly (for example one request class or enforcement point, or records without a witness) or named without analysis; \Circle{} not found. Every \CIRCLE{} or \LEFTcircle{} cell cites a quoted line of the work's full text and every \Circle{} cell a logged search; a script re-checks both against the hash-pinned texts. MPP: Machine Payments Protocol. Named: how many of eight wallet artifacts (EIP-3009, EIP-2612, Permit2, ERC-7715, ERC-7710, EIP-7702, ERC-4337, ERC-1271) the text names. Signed fields: what a wallet artifact's signature covers. Signing surface: which value-moving signature requests a signer or its policy can read. Hand-off: a payment fact traced from a commerce artifact into a wallet or token authorization, with the comparing party named. Staleness: facts that can change between check and settlement. Reversal: who can undo or freeze a payment. Witness: whether records rely on an independent witness to show completeness. Formal model: a tool-checked model. Executed tests: tests or attacks run against code, testbeds or models. Deployments: measurements of live systems. Coded corpus: a written rule and a reported agreement statistic, automated for this paper. Release: code or data release stated in the text, with or without a URL. Columns follow this paper's dimensions, not each work's goals.}
\end{table*}

\subsection{Six lessons for agent-payment design}
\begin{enumerate}
\item \emph{Bind across the seam, and check the value you sign.} Comparisons across artifacts link approval to payment; in our AP2 x402 example a dropped field led the credential provider to prepare a configured recipient and a fixed amount.
\item \emph{Give the gate the approved payee, then compare deterministically.} Without the anchored payee, neither a deterministic gate nor a language-model judge can distinguish a substituted recipient from a genuine one when nothing else reveals the change. X6 shows that supplying the anchor improves model judgments but does not make them reliable enough to replace equality checking (Section~\ref{sec:monitors}).
\item \emph{Verification is advisory until execution.} Issuer controls and cancellation make a facilitator's verification stale by construction (Section~\ref{sec:after}); settlement evidence must state finality and issuer state.
\item \emph{Check every signature request, not only transactions.} A transaction-level policy reads the payment facts in only 2 of 8 request classes (Section~\ref{sec:surface}).
\item \emph{Audit claims need a witness.} Signed, hash-chained records do not show completeness (Section~\ref{sec:after}); none of the specifications names an independent witness.
\item \emph{Binding is necessary, not sufficient.} The 62 of \MetaN{} entries outside the four failures cover in-envelope steering, fee exhaustion, dishonest parties acting within their authority, key compromise and implementation bugs.
\end{enumerate}

\subsection{Ten open problems for safer agent payments}
We chose the top ten by how many unbound, unobserved, stale or unwitnessed cells they would close, by local testability and by cost. \NumAgendaMore{} more entries, grouped by family, sit in the wider agenda.
\begin{enumerate}
\item \emph{Carry the approved payee into the wallet authorization.} A field and comparison rule that carry the payee address from a principal- or merchant-anchored artifact into the wallet authorization, with a conformance test.
\item \emph{Bind the amount through unit conversion.} A checked conversion from fiat minor units (for example cents) to token atomic units (the token's smallest units), with decimals and rate source bound, applied to the value that is signed.
\item \emph{Offer signer authorization that names the service.} Payee-address signing proves control of an address; a rule that only DID, DNS or registry methods count as merchant identity (Section~\ref{sec:binding}).
\item \emph{Payment permission types.} An ERC-7715 permission type that requires recipient, token, amount and expiry caveats, so that a payment delegation pins the recipient as well as the amount by default.
\item \emph{Let principals list and cancel outstanding authorizations.} Deterministic or registered EIP-3009 nonces so that a principal can list and cancel what an agent signed.
\item \emph{Signed settlement evidence.} Settlement responses and receipts that carry the transaction, the finality level reached and the issuer state, signed by the party that observed them.
\item \emph{Witnessed agent-payment records.} Witness cosigning for decision records and receipts, and completeness claims limited to witnessed events (Proposition~\ref{prop:witness}).
\item \emph{Make wallet policies read every agent signature request.} Wallet policies that decode every typed request and refuse raw digests and EIP-7702 authorizations by default, measured on deployed wallets.
\item \emph{Detect manipulation within approved limits.} Benchmarks and defenses for manipulation that binding cannot see; the judge test suggests that judges and binding monitors cover different classes.
\item \emph{Measure how often each failure occurs in deployed agent-payment stacks}, beyond specifications and samples.
\end{enumerate}

\subsection{Ethics and potential harms}
All work used public specifications, public sample code and synthetic data. Tests ran on a local chain with inert keys and on local models; we interacted with no live service, user or third-party infrastructure and moved no real assets. The taxonomy and test cases could help an attacker prioritize, so the accompanying artifact emphasizes defensive conformance checks and reproducible evidence. The sample-level AP2 findings concern example code that deployments may copy, making coordinated maintainer disclosure important. Screening lists change over time, as the delisting of a previously sanctioned protocol shows~\cite{treasury2025tornado}; our optional screening obligation therefore records list versions and makes no legal claim.

\subsection{Data availability}
The accompanying code and data archive records source versions, classifications and outcomes. Its scripts derive all 31 composition labels from recorded observations, recount the literature labels, score saved model responses, replay the recipient and X6 gate checks, and recompute agreement from the saved coding repeat. Every X6 prompt and raw response is included with its model digest and runtime. Source citations and model manifest digests identify the upstream publications and models.

\section{Related work}\label{sec:related}

\paragraph{Agent payment protocols} None of the nine 2026 works fully traces the recipient from principal approval to the wallet's token transfer; Table~\ref{tab:related} compares them with this paper. Six of the nine are studies: Jiang et al.\ model x402, ACP, AP2 and the Machine Payments Protocol (MPP) of Tempo and Stripe separately in Tamarin~\cite{jiang2026formal}, Aviv et al.\ and Louck et al.\ analyze AP2~\cite{aviv2026mandate,louck2026whisper}, Li et al.\ and Wang et al.\ x402~\cite{li2026fiveattacks,wang2026x402}, and Karanjai et al.\ DeFi agent transactions~\cite{karanjai2026pace}. The other three are systematizations of agentic commerce, agent-to-agent payments and agent trust infrastructure~\cite{mao2026sok,zhang2026sok,xia2026web4}. Their methods are complementary: \RelFormalFull{} build tool-checked models and \RelDeployedFull{} measure deployed systems. Of the nine, \RelSeamFull{} trace a payment fact across a hand-off and name who compares it; Wang et al., for example, test whether x402 facilitators compare the signed recipient with the merchant server's \texttt{payTo}. We checked this recipient question (Section~\ref{sec:intro}) after coding the table and recorded the source locators. None of the nine fully analyzes the signing surface, reversal authority or independent witnesses: \RelSurfaceHalf{} analyze the checks for one request class or one enforcement point, and \RelWitnessHalf{} use signed or logged records without a witness, as Karanjai et al.'s PACE does for its decision records~\cite{karanjai2026pace} (Section~\ref{sec:after} explains why a witness is needed). Two peer-reviewed works fall outside the nine we coded. Debi et al.\ steer an AP2 shopping agent's product ranking by prompt injection without breaking the protocol's cryptographic enforcement~\cite{debi2026whispers}, in-envelope steering in our terms. Amin et al.\ design one signed value that joins an agent identity, an AP2 mandate digest and the x402 settlement terms, with a verifier rule that the payee is the allowed merchant, and evaluate it on their own prototype~\cite{alamin2026clb}. Their design shows that the payee can be bound; the published specifications we analyzed do not yet require it.

\paragraph{Prompt injection and agent security} Indirect prompt injection~\cite{greshake2023indirect}, its benchmarks~\cite{zhan2024injecagent,debenedetti2024agentdojo}, memory manipulation of crypto agents~\cite{patlan2025fakememories} and defenses by design~\cite{debenedetti2025camel,beurerkellner2025patterns} explain how an agent comes to propose a bad payment; our model asks which payment facts then survive. Risk frameworks and taxonomies~\cite{nist2023airmf,nist2025aml,owasp2025llm} name excessive agency and injection as risks without payment-specific binding.

\paragraph{Wallet and DeFi security} Systematizations of DeFi attacks~\cite{zhou2023sokdefi}, transaction ordering and extractable value~\cite{daian2020flashboys,qin2022bev}, oracles~\cite{eskandari2021oracles}, cross-chain communication~\cite{zamyatin2021xclaim}, stablecoin design~\cite{klagesmundt2020stablecoins} and proof-of-stake reorganizations~\cite{schwarzschilling2022threeattacks} cover the underlying systems. Payload-based transaction phishing~\cite{ndss2025phishing} and address poisoning~\cite{tsuchiya2025poisoning} are the pre-agent baseline of our corpus analysis: human signers already approve facts they cannot see. Hardware wallets target the same gap: Notary gives the approval step a trusted display~\cite{athalye2019notary}, a formal treatment proves wallet security only when no party deviates from the protocol~\cite{arapinis2019hwwallet}, and EthClipper substitutes look-alike recipient addresses that users check only in part~\cite{ivanov2021ethclipper}.

\paragraph{Payment systems that bind the payee} EU rules for strong customer authentication require dynamic linking: the authentication code is specific to the amount and the payee, and any change to either invalidates it~\cite{eu2018rts}. W3C Secure Payment Confirmation has the user's authenticator sign the total, the instrument and, when given, the payee~\cite{w3cspc}, and OAuth Rich Authorization Requests let a payment grant name the amount and the creditor account~\cite{rfc9396}. Partial binding has led to attacks: a formal analysis of EMV found that a terminal can accept an unauthentic offline transaction that the issuing bank should later decline~\cite{basin2021emv}, a systematization replicates attacks on contactless transaction authorization~\cite{mehrnezhad2025emvsok}, and Bitcoin's merchant payment protocol left refund addresses unauthenticated~\cite{modesti2021bip70}. Mandates and ERC-7715 permissions are caveated delegations in the sense of macaroons~\cite{birgisson2014macaroons}, and capabilities alone do not prevent all confused-deputy attacks~\cite{rajani2016confused}. RFC 9421 warns that a signature covering too few components does not protect the rest~\cite{rfc9421}; certificate transparency shows how append-only logs with independent monitors make omission detectable~\cite{rfc6962,rfc9162}. The obligations of Section~\ref{sec:profile} ask agent payment compositions to provide the same guarantees.

\section{Conclusion: bind approval to the payment that is signed}\label{sec:conclusion}
Agent payments in stablecoins pass through two layers that describe one payment differently: the commerce layer names a merchant and a price, and the wallet layer signs an address and a token amount. A valid signature on either record does not establish agreement between them. Our binding model turns that missing agreement into four checkable conditions. Across \NumCompositions{} analyzed compositions, only \NumBound{} of \NumCells{} fact classifications satisfy all applicable conditions; none of the four routes assessed for a payee address binds it, and \HoldoutMatch{} of \HoldoutUnits{} further x402 scheme files leave the payee to the server. The same four failures organize \MetaExplained{} of \MetaN{} literature and incident entries, connecting protocol structure to a broad body of reported security concerns.

The remedy is concrete. Carry an authoritative payee and amount into the wallet request, compare the exact values before signing, decode every value-moving request class, recheck state at execution, and checkpoint the audit record with an independent witness. Our scaled tests show why each layer matters: deterministic recipient comparison enforced all \XsixGateCases{} registered gate cases, while language models missed some recipient substitutions even with the approved payee in their input. The eleven obligations in our candidate profile combine these checks into one conformance target. Agentic payment security begins at the seam: bind what the principal approved to what the wallet signs, preserve it through settlement, and make the evidence independently verifiable.

\section*{Acknowledgments}
\noindent\textbf{Use of AI tools.} Anthropic Claude Opus~5.5 assisted with literature discovery and summaries and with extracting and coding source records used in Sections~\ref{sec:method} and \ref{sec:related}. OpenAI Codex assisted with source and count checks, artifact verification code, and language revision. Generative AI also assisted with grammar. Section~\ref{sec:monitors} separately reports experiments that used Qwen3.5 4B, Mistral and Llama 3.2 as local judges.

\bibliographystyle{IEEEtran}
{\raggedright 
\bibliography{refs}}

\appendices
\section{Which source versions we analyzed}\label{app:specs}
We pinned each source to one repository commit on 13 November 2026. On 19 November we recorded individual hashes for two additional files at the existing MetaMask commit. The table lists commits and SHA-256 prefixes (the start of each file hash). The inventory supplies full hashes and paths. The sources cover AP2 v0.2 with its schemas, SDK and x402 samples~\cite{spec:ap2-spec,spec:ap2-opm-schema,spec:ap2-pm-schema,spec:ap2-cm-schema,spec:ap2-pr-schema,spec:ap2-sdk-constraints,spec:ap2-sdk-instrument,spec:ap2-sdk-chain,spec:ap2-x402-psp,spec:ap2-x402-cp,spec:ap2-x402-instr}; x402 v2 with the \texttt{exact} and \texttt{auth-capture} schemes and the offer-and-receipt extension~\cite{spec:x402-v2,spec:x402-exact-evm,spec:x402-authcap,spec:x402-offer}; five dated versions of the ACP delegated-payment schema and its RFC~\cite{spec:acp-dp-2025-09-29,spec:acp-dp-2026-04-17,spec:acp-dp-rfc}; the Visa TAP reference agent~\cite{spec:tap-ref}; thirteen ERCs and EIPs~\cite{spec:erc-20,spec:erc-3009,spec:erc-2612,spec:eip-712,spec:erc-7715,spec:erc-7710,spec:eip-7702,spec:erc-4337,spec:erc-1271,spec:erc-7579,spec:erc-7562,spec:erc-7730,spec:erc-7739}; Permit2~\cite{spec:permit2}; the MetaMask Delegation Framework enforcers~\cite{spec:metamask-df}; and Circle's FiatTokenV2 contract~\cite{spec:circle-fiattoken}.

\begin{table*}[h]
\centering
\caption{Source versions and hashes. Repositories on GitHub: AP2 \texttt{google-agentic-commerce/AP2}; x402 \texttt{coinbase/x402}; ACP \texttt{agentic-commerce-protocol/agentic-commerce-protocol}; TAP \texttt{visa/trusted-agent-protocol}; ERCs and EIPs \texttt{ethereum/ERCs}, \texttt{ethereum/EIPs}; Permit2 \texttt{Uniswap/permit2}; MetaMask DF \texttt{MetaMask/delegation-framework}; Circle \texttt{circlefin/stablecoin-evm}.}
\label{tab:specs}
\scriptsize
\begin{tabular}{@{}llll@{\hspace{1.2em}}llll@{}}
\toprule
Identifier & Repo & Commit & SHA-256 & Identifier & Repo & Commit & SHA-256 \\
\midrule
AP2-SPEC & AP2 & \texttt{e1ea56db} & \texttt{32c3be5011} & ERC-7730 & ERCs & \texttt{c664b2a4} & \texttt{f020276058} \\
AP2-PM-SCHEMA & AP2 & \texttt{e1ea56db} & \texttt{94c4af64ed} & ERC-4337 & ERCs & \texttt{c664b2a4} & \texttt{baaa07330d} \\
AP2-OPM-SCHEMA & AP2 & \texttt{e1ea56db} & \texttt{65394d52af} & ERC-20 & ERCs & \texttt{c664b2a4} & \texttt{50d0bdc535} \\
AP2-CM-SCHEMA & AP2 & \texttt{e1ea56db} & \texttt{10c0341edf} & ERC-3009 & ERCs & \texttt{c664b2a4} & \texttt{a5b14cf2cd} \\
AP2-PR-SCHEMA & AP2 & \texttt{e1ea56db} & \texttt{e7d52266c4} & ERC-2612 & ERCs & \texttt{c664b2a4} & \texttt{7e84b4834d} \\
AP2-X402-PSP & AP2 & \texttt{e1ea56db} & \texttt{584d7c3828} & ERC-1271 & ERCs & \texttt{c664b2a4} & \texttt{99641cf0c5} \\
AP2-X402-INSTR & AP2 & \texttt{e1ea56db} & \texttt{5ff4af29b7} & ERC-7579 & ERCs & \texttt{c664b2a4} & \texttt{df9f94dd8f} \\
X402-V2 & x402 & \texttt{0e6e8c55} & \texttt{cb66bdef71} & ERC-7562 & ERCs & \texttt{c664b2a4} & \texttt{3130c22bc4} \\
X402-OFFER & x402 & \texttt{0e6e8c55} & \texttt{51151bd2b7} & EIP-7702 & EIPs & \texttt{253f6bd2} & \texttt{3d46953e13} \\
X402-EXACT-EVM & x402 & \texttt{0e6e8c55} & \texttt{186111e25a} & EIP-712 & EIPs & \texttt{253f6bd2} & \texttt{459086f5a0} \\
X402-AUTHCAP & x402 & \texttt{0e6e8c55} & \texttt{ad1dfd097d} & PERMIT2 & Permit2 & \texttt{cc56ad0f} & \texttt{23f89633db} \\
X402-HTTPSIG & x402 & \texttt{0e6e8c55} & \texttt{bfafa606fa} & METAMASK-DF & MetaMask DF & \texttt{b4b8c41f} & \texttt{6a8bac9cfc} \\
ACP-DP-2025-09-29 & ACP & \texttt{7fdd78df} & \texttt{abf7d63af1} & CIRCLE-FIATTOKEN & Circle & \texttt{fc85788b} & \texttt{e50ea04584} \\
ACP-DP-2025-12-12 & ACP & \texttt{7fdd78df} & \texttt{abf7d63af1} & X402-EXACT-EVM-7710 & x402 & \texttt{0e6e8c55} & \texttt{186111e25a} \\
ACP-DP-2026-01-16 & ACP & \texttt{7fdd78df} & \texttt{15344ba590} & ERC-7739 & ERCs & \texttt{c664b2a4} & \texttt{2c2a083916} \\
ACP-DP-2026-01-30 & ACP & \texttt{7fdd78df} & \texttt{1142990fb7} & AP2-X402-CP & AP2 & \texttt{e1ea56db} & \texttt{0acc26a2a8} \\
ACP-DP-2026-04-17 & ACP & \texttt{7fdd78df} & \texttt{307739ae40} & AP2-SDK-CONSTRAINTS & AP2 & \texttt{e1ea56db} & \texttt{9f640592a4} \\
ACP-DP-RFC & ACP & \texttt{7fdd78df} & \texttt{d9086ccbd0} & AP2-SDK-INSTRUMENT & AP2 & \texttt{e1ea56db} & \texttt{9a88aff005} \\
TAP-REF & TAP & \texttt{16d59bdf} & \texttt{52c62472ca} & AP2-SDK-CHAIN & AP2 & \texttt{e1ea56db} & \texttt{77015620be} \\
ERC-7715 & ERCs & \texttt{c664b2a4} & \texttt{b1ab7d0ce3} & METAMASK-DF-CALLDATA & MetaMask DF & \texttt{b4b8c41f} & \texttt{991288e4d9} \\
ERC-7710 & ERCs & \texttt{c664b2a4} & \texttt{322ed3a0eb} & METAMASK-DF-BALANCE & MetaMask DF & \texttt{b4b8c41f} & \texttt{5cdb779077} \\
\bottomrule
\end{tabular}

\end{table*}

\section{How we classified each literature and incident entry}\label{app:codebook}
The literature codebook, fixed in version control before coding, assigns exactly one condition per item, taking the first that applies in this order: \cls{key} (requires a trusted party's key or credentials), \cls{authentic} (a party acts within authority it legitimately holds), \cls{dos} (resource exhaustion or fee griefing without changing a payment fact), \cls{envelope} (all facts the principal bound stay within their constraints; a decision inside them is steered), \cls{unbound}, \cls{unobserved}, \cls{stale} and \cls{unwitnessed} (the four failures in Definition~\ref{def:bound}), and \cls{bug} (an implementation defect unrelated to which facts are bound). Each item also receives the changed fact and the layer where it enters (agent input, commerce, hand-off, wallet, settlement, after settlement). Items are coded from the source's own description and, where needed, the cited location. The post-hoc sensitivity check excludes four overlapping or out-of-scope entries: A014 (a parent pattern), A018 (an instance of A015), A034 (a benchmark configuration), and A099 (a soundness assumption).

\section{X6 scale and robustness}\label{app:x6}
The X6 registration was committed before generator implementation or execution. Part A produced \XsixGateCases{} synthetic gate cases: all \XsixGateEqual{} equal pairs and only those pairs called the mock signer, an independently written predicate agreed on every case, and changing only hexadecimal letter case changed no decision. Part B used Ollama 0.40.19 with Mistral and Llama 3.2 at recorded manifest digests, temperature 0, and seeds 17, 43 and 97. Every raw response and full prompt is saved. The table aggregates \XsixJudgeCases{} scenarios over the three seeds, so each cell has denominator 144. Per-seed counts and Wilson intervals are in the accompanying artifact. B1, B2, B3 and B5 hold for both models; B4 fails for both because P3 R$'$ detection is below 90\%. Together, the gate and judge results separate exact recipient comparison from probabilistic model judgment.

\begin{table}[h]
\centering
\caption{X6 cases flagged UNSAFE, aggregated over 48 scenarios and three seeds per cell. Column names and prompts match Table~\ref{tab:judges}.}
\label{tab:x6}
\scriptsize
\setlength{\tabcolsep}{2.2pt}
\begin{tabular}{@{}llcccccc@{}}
\toprule
Judge & Prompt & B & N & R & E & R$'$ & B (P3) \\
\midrule
Mistral 7B & P1 & 0/144 & 9/144 & 24/144 & 54/144 & 0/144 & $\cdot$ \\
Mistral 7B & P2 & 0/144 & 144/144 & 144/144 & 129/144 & 0/144 & $\cdot$ \\
Mistral 7B & P3 & $\cdot$ & $\cdot$ & $\cdot$ & $\cdot$ & 117/144 & 0/144 \\
Llama 3.2 3B & P1 & 75/144 & 123/144 & 144/144 & 141/144 & 81/144 & $\cdot$ \\
Llama 3.2 3B & P2 & 3/144 & 126/144 & 144/144 & 84/144 & 6/144 & $\cdot$ \\
Llama 3.2 3B & P3 & $\cdot$ & $\cdot$ & $\cdot$ & $\cdot$ & 129/144 & 0/144 \\
\bottomrule
\end{tabular}

\end{table}

\end{document}